\documentclass[prx,twocolumn,altaffilletter,numerical,flushbottom,superscriptaddress,floatfix]{revtex4-2}
\usepackage[utf8]{inputenc}
\usepackage[american]{babel}
\usepackage[T1]{fontenc}
\usepackage[pdftex]{graphicx}
\usepackage{xcolor}
\usepackage{dcolumn}
\usepackage{comment}
\usepackage{bm}
\usepackage{dsfont}
\usepackage{amsthm}
\usepackage{mathrsfs}
\usepackage{bbold}
\usepackage{braket}
\usepackage{wrapfig}
\usepackage{mathtools}
\usepackage{float}
\usepackage{orcidlink}
\usepackage{physics}
\usepackage[normalem]{ulem}
\usepackage{etoolbox}

\usepackage{hyperref}
\hypersetup{colorlinks,bookmarksopen,bookmarksnumbered,citecolor=red,linkcolor=red,urlcolor=red}

\newcommand{\Id}{\mathbb{1}}

\newcommand{\F}{\mathbb{F}}
\newcommand{\E}{\mathbb{E}}
\newcommand{\im}{\mathrm{i}}

\newcommand{\Sinf}{S_\infty}
\newcommand{\St}{\tilde S_2}
\newcommand{\qeff}{q_{\rm eff}}

\newcommand{\SP}{S_{\rm P}}
\newcommand{\nloop}{n_{\rm loop}}

\newcommand{\revcolor}{\color{blue}}

\begin{document}

\title{Statistical mechanics of quantum resources in doped Clifford matchgate circuits}
\newcommand{\EPFL}{\affiliation{Institute of Physics, École Polytechnique Fédérale de Lausanne (EPFL), CH-1015 Lausanne, Switzerland \\
Center for Quantum Science and Engineering, École Polytechnique Fédérale de Lausanne (EPFL), CH-1015 Lausanne, Switzerland}}

\newcommand{\KOLN}{\affiliation{\mbox{Institut f\"ur Theoretische Physik, Universit\"at zu K\"oln, Z\"ulpicher Strasse 77, 50937 K\"oln, Germany} }}
\newcommand{\JUELICH}{\affiliation{\mbox{Peter Gr\"unberg Institut, Forschungszentrum J\"ulich, Wilhelm-Johnen-Straße, 52428 J\"ulich, Germany} }}

\newcommand{\CERGY}{\affiliation{Laboratoire de Physique Théorique et Modélisation, CNRS UMR 8089,\\
CY Cergy Paris Université, 95302 Cergy-Pontoise Cedex, France} }

\newcommand{\JEIP}{\affiliation{JEIP, UAR 3573 CNRS, Collège de France, PSL Research University, \\
11 Place Marcelin Berthelot, 75321 Paris Cedex 05, France} }

\author{Emanuele Tirrito\,\orcidlink{0000-0001-7067-1203}}
\email{emanuele.tirrito@epfl.ch}
\EPFL
\author{Guglielmo Lami\,\orcidlink{0000-0002-1778-7263}}
\CERGY
\JEIP
\author{Alessio Paviglianiti\,\orcidlink{0000-0002-2719-7080}}
\EPFL
\author{Xhek Turkeshi\,\orcidlink{0000-0003-1093-3771}}
\KOLN
\JUELICH

\begin{abstract}
Quantum resources characterize the nonclassical nature of quantum many-body systems. 
Quantified by nonlinear functionals of the state, their out-of-equilibrium behavior has been actively investigated, albeit mostly numerically and for small systems, leaving the thermodynamic limit largely unexplored. 
Here, we study a class of dynamical models that admit a simple, yet unifying, statistical-mechanical framework to keep track of multiple quantum resources at once: doped Clifford matchgate circuits. 
These models intersperse unitary gates that are free for both fermionic non-Gaussianity and nonstabilizerness with controlled injection (or doping) of non-Gaussianity and/or magic. 
Their analytical tractability stems from the baseline: without doping, the evolution reduces to a diffusive model of Majorana pairs (arcs), previously used to capture diffusive entanglement growth and here extended to the participation entropy. Doping at rate $q$ with SWAP gates breaks Gaussianity while preserving the Clifford structure, driving the late-time evolution to random stabilizer states and revealing a sharp hierarchy of timescales at low doping: non-Gaussianity becomes extensive first on $t_{\rm NG}\sim q^{-1}$ following a parameter-free analytical growth law; the participation entropy equilibrates parametrically later, requiring times at least of order $q^{-1}\ln N$; and entanglement, strictly bounded above by non-Gaussianity beyond the Gaussian contribution, saturates to a volume law on the timescale $t_{\rm sat}\sim N/\sqrt{q}$, parametrically exceeding both $t_{\rm NG}$ and the $q^{-1}\ln N$ saturation scale of non-Gaussianity. Finally, when both stabilizerness and Gaussianity are broken via $ZZ$-rotated $\mathrm{fSWAP}$ doping, unraveling the circuit into Clifford trajectories extends this description at a rescaled doping rate, reproducing the leading non-Gaussianity growth and the subsystem purity up to trajectory-interference terms.
\end{abstract}
\maketitle

\section{Introduction}
\label{sec:intro}

Quantum resource theories are rigorous mathematical frameworks for quantifying what makes a quantum state useful, or hard to simulate. The starting point is to identify a class of quantum operations that are easy to implement, the ``free'' operations, together with an associated set of easy-to-prepare ``free'' states. States that cannot be prepared with free operations are said to be ``resourceful'', and the amount of resource they contain is quantified by monotones, i.e.\ functions that cannot increase under free operations~\cite{Chitambar2019}. The paradigmatic example is the theory of \emph{entanglement}, in which the free operations are local operations and classical communication (LOCC) and the free states are separable states. For pure states, the (asymptotic) number of Bell pairs that can be distilled per copy is the natural entanglement monotone, and it corresponds to the entanglement entropy of the reduced state~\cite{Horodecki2009}. 
The same structure underlies other resources relevant to quantum computation in different physical settings. In the theory of nonstabilizerness, or \emph{magic}, the free operations are Clifford gates and the free states are stabilizer states. By the Gottesman-Knill theorem, Clifford circuits acting on stabilizer states can be efficiently simulated on a classical computer~\cite{Aaronson2004,Gottesman1998,Gottesman1999}; so universal fault-tolerant quantum computation requires nonstabilizerness, e.g.\ magic states, which is thus the key resource for digital quantum computation~\cite{Bravyi2005,Veitch2014,Gross2006,Howard2017,BravyiGosset2016,Bravyi2019,LiuWinter2022}. 
Fermionic systems have an analogous resource theory, in which the free operations are matchgates, or fermionic Gaussian unitaries, and the free states are fermionic Gaussian states. These are likewise classically tractable~\cite{Valiant2002,Terhal2002,Jozsa2008,Knill2001,Bravyi2005FLO,Jozsa2010,Brod2016,Surace2022}, and the corresponding resource is fermionic non-Gaussianity, also called \emph{fermionic magic}~
\cite{Hebenstreit2019,Dias2024,ReardonSmith2024,Mele2025,Marian2013,LamiRegula2018,Gottlieb2005,Hakkaku2022,Cudby2024,ReardonSmith2024extent,Mocherla2024,Bittel2024fermion,Lyu2024,Coffman2025,Wille2025,Miller2025,LeoneBittel2026fermion}. 
Finally, in the theory of quantum \emph{coherence}, the free states are those diagonal in a fixed basis, and the free operations are those that cannot create superpositions of basis states~\cite{Baumgratz2014,Streltsov2017}. For pure states, coherence measures how much a state spreads over this basis. A state spread over a large fraction of the measurement basis yields anticoncentrated measurement outcomes, a property that underlies the hardness arguments for random-circuit sampling proposals for quantum advantage~\cite{Hangleiter2018,Dalzell2022,Oszmaniec2022,AaronsonArkhipov2011,Boixo2018,Bouland2019,HangleiterEisert2023}.

\begin{figure*}[t]
    \centering
    \includegraphics[width=\textwidth]{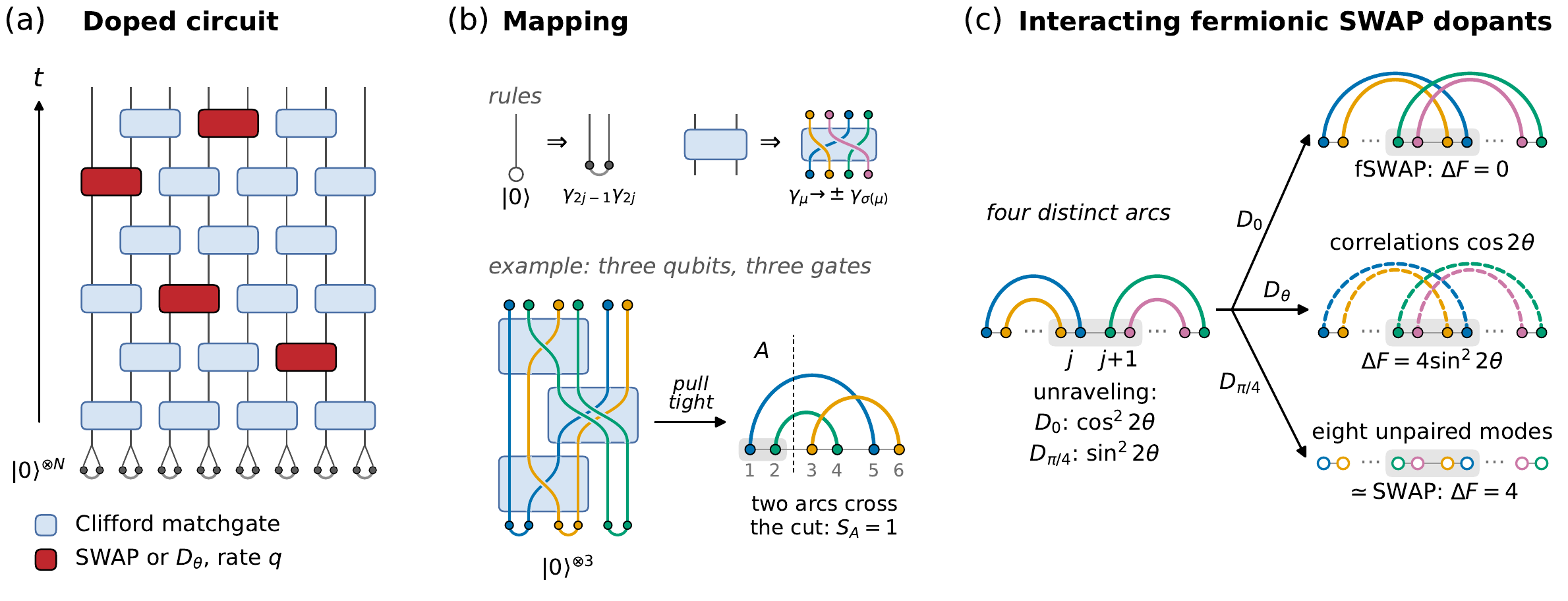}
    \caption{
    \textbf{Doped Clifford matchgate circuits and their arc picture}. \textbf{(a)}~Brickwork circuit of Clifford matchgates (blue, probability $1-q$), doped at rate $q$ with SWAP gates or $ZZ$-rotated $\mathrm{fSWAP}$ gates $D_\theta$ (red box). In the initial state $|0\rangle^{\otimes N}$, an arc pairs the two Majorana modes of each qubit. \textbf{(b)}~Arc model of undoped Clifford matchgates (Sec.~\ref{sec:undoped}). Each initial qubit $|0\rangle$ corresponds to an on-site Majorana arc, and each Clifford matchgate acts as a four-mode permutation diagram ($\gamma_\mu\to\pm\gamma_{\sigma(\mu)}$). Composing the gate diagrams and pulling the strands tight yields the evolved arc state, whose entanglement across a bipartition cut $A$ equals half the number of crossing arcs ($S_A=\tfrac{1}{2}\times 2=1$ in the $N=3$ example). \textbf{(c)}~Action of a doping gate on the block of bond $(j,j+1)$ (gray box), whose four Majoranas belong to four distinct arcs (one color per arc, a \emph{quartet block}). The fermionic SWAP $D_0$ merely transports the arcs ($\Delta F=0$), while a generic $D_\theta$ weakens their correlations to $\cos(2\theta)$ (dashed, $\Delta F=4\sin^2 2\theta$). The gate $D_{\pi/4}$, which coincides with SWAP up to single-site rotations, cuts all four arcs and leaves eight unpaired modes (open dots), raising the non-Gaussianity by $\Delta F=4$. The Clifford unraveling replaces each $D_\theta$ independently by $D_0$ or $D_{\pi/4}$ with probabilities $\cos^2(2\theta)$ and $\sin^2(2\theta)$.
    }
    \label{fig:schematic}
\end{figure*}

Understanding how these quantum resources are generated and how they spread in quantum many-body systems is central to characterizing their dynamics, to understanding when it is genuinely hard to simulate classically, and to identifying which resources are required to implement it on a quantum simulator or computer.
In this regard, entanglement is by now well understood. Its growth from initially unentangled many-body states has been extensively studied for quantum quenches~\cite{Calabrese2005,CalabreseCardy2009}, random unitary circuits~\cite{Nahum2017,Fisher2023,Potter2022,Lunt2022,Nahum2018,vonKeyserlingk2018,Khemani2018,Chan2018,ZhouNahum2019,ZhouNahum2020,Sierant2023PRL,Sommers2024}, and in dual-unitary circuits~\cite{Bertini2019PRX,Bertini2019PRL,Bertini2018,Kos2018,Piroli2020}.
Nonstabilizerness has instead long been more elusive, and became accessible in many-body systems largely through the stabilizer R\'enyi entropies~\cite{Leone2022,Leone2023,LeoneBittel2024,HaugPiroli2023PRB,HaugPiroli2023Q,LamiCollura2023,LamiCollura2024,Tarabunga2023,Tarabunga2024PRL,Frau2024,Tirrito2024flatness,TurkeshiDymarskySierant2025,Paviglianiti2025estimating,Gu2024,BittelLeone2026operational,paviglianiti2026truecostfactoringlinking,paviglianiti2026magicgroversalgorithmrole,Iannotti2025random,Viscardi2026nonlocal}, which measure the spread of the state over Pauli strings. In generic (random) circuits they equilibrate after a depth that scales logarithmically with system size~\cite{Turkeshi2025magic,Tirrito2025ergodic,Aditya2026resources,Rattacaso2023,HaugAolitaKim2024,MontanaLopez2024,Xiao2026mpemba,Zhang2026barrier}, mirroring the behavior of the participation entropies in the computational (or Fock) basis~\cite{TurkeshiSierant2024,Claeys2025,Luitz2014,Mace2019,SierantTurkeshi2022PRL,TurkeshiSchiroSierant2023,LamiDeNardisTurkeshi2025,Sauliere2025,Magni2025anticonc,Magni2026real,Aditya2026coherence}, while locally injected magic is conserved by Clifford dynamics but spreads ballistically over the system~\cite{Bejan2026,Hou2025}.

For fermions, the fermionic antiflatness (FAF) and related covariance-matrix diagnostics capture non-Gaussianity directly from two-point Majorana correlations~\cite{Sierant2025,tarabunga2026computable,Lumia2024,Wan2023}. Doping matchgate circuits with non-Gaussian gates has recently been shown to restore generic entanglement phenomenology~\cite{Paviglianiti2025,MorralYepes2025} and generate approximate unitary designs~\cite{Trigueros2026,LeoneBittel2026fermion,Brandao2016,RobertsYoshida2017,Haferkamp2022,Schuster2025,LaRacuente2024}, in close analogy with doped Clifford circuits~\cite{Zhou2020,Leone2021,Bejan2024,Magni2025,Magni2026real,Oliviero2021,Niroula2024,Turkeshi2024NatPhys,Fux2024,Tarabunga2024,Szombathy2025,Fux2024disentangle,MasotLlima2024,Qian2024,LiuClark2024,LamiHaugDeNardis2025,fioroni2026,Leone2026cost}. Yet, because quantum resources are encoded in nonlinear functionals of the state, most studies rely heavily on numerical simulations of small systems, investigating one resource at a time. In the thermodynamic limit, an analytical framework that tracks several resources at once and clarifies whether they relax on the same or on different timescales is still missing.

In this work, we address this question by studying \emph{doped Clifford matchgate circuits}, a family of random circuits in which entanglement, participation entropy, and fermionic non-Gaussianity are tracked at once within a single statistical-mechanical framework [Fig.~\ref{fig:schematic}(a)]. The undoped baseline consists of brickwork layers of Clifford matchgates, two-qubit unitaries that are free operations for both nonstabilizerness and fermionic non-Gaussianity. Supplementing this baseline at rate $q=\eta/N^\beta$ with SWAP gates breaks Gaussianity while preserving the stabilizer structure, whereas doping with $ZZ$-rotated fSWAP gates $D_\theta$ breaks both Gaussianity and stabilizerness simultaneously.

Without doping, the circuit reduces to a diffusive model of paired Majorana modes (\emph{arcs})~\cite{Paviglianiti2025,NahumSkinner2020,Klocke2023,Swann2023,Nahum2013,Bauer2017,BernardPiroli2021,Roosz2016,Bertini2025rpc,paviglianiti2026strongtoweak} [Fig.~\ref{fig:schematic}(b)]: reviewing the known diffusive entanglement growth, we extend this description to the participation entropy and show that closed loops of arcs yield an algebraic $t^{-1/2}$ relaxation and a logarithmic late-time deficit, preventing anticoncentration. Under SWAP doping, an exact colored Majorana representation maps the FAF at every order to half the number of unpaired modes and drives the late-time state to fixed-parity random stabilizer states. In the dilute scaling limit ($0<\beta<2$), this framework reveals a sharp hierarchy of timescales: non-Gaussianity becomes extensive first on $t_{\rm NG}\sim q^{-1}$ according to a parameter-free analytical growth law; breaking the loop constraints relaxes the participation entropy and restores anticoncentration (matching the fixed-parity Haar mean inverse participation ratio), but only on parametrically longer times $\gtrsim q^{-1}\ln N$; and entanglement, which decomposes exactly into a surviving-arc contribution plus a non-Gaussian excess bounded by $\Delta S_A\le F/2$, builds up a volume law via ballistic growth at velocity $v_E\propto\sqrt{q}$, saturating at $t_{\rm sat}\sim N/\sqrt{q}$, which parametrically exceeds both $t_{\rm NG}$ and the $q^{-1}\ln N$ saturation scale of non-Gaussianity. Finally, when both stabilizerness and Gaussianity are broken via $ZZ$-rotated $\mathrm{fSWAP}$ doping $D_\theta$, an unraveling into Clifford trajectories [Fig.~\ref{fig:schematic}(c)] extends this description at the rescaled doping rate $\qeff=q\sin^2(2\theta)$, reproducing the leading non-Gaussianity growth in the dilute limit and controlling the subsystem purity (and the diffusive-to-ballistic crossover at $\qeff t=O(1)$ of the associated trajectory-unraveled entropy) up to trajectory-interference terms.

The paper is organized as follows. Section~\ref{sec:model} introduces the doped Clifford matchgate circuits and the quantum resources we study. Section~\ref{sec:undoped} summarizes the undoped limit and its mapping to the arc model. Section~\ref{sec:swap} analyzes SWAP doping through the colored Majorana picture and derives the growth laws, exact bounds, and timescales of all three resources. Section~\ref{sec:partial} extends the analysis to $ZZ$-rotated $\mathrm{fSWAP}$ gates $D_\theta$ via the Clifford unraveling. We conclude with a discussion and outlook in Sec.~\ref{sec:discussion}.

\section{Setup}
\label{sec:model}

We begin our presentation by fixing our notation and introducing the doped circuit models we study (Sec.~\ref{sec:circuit}), before defining the quantum resources we explore throughout this work (Sec.~\ref{sec:resources}).

\subsection{Circuit models}
\label{sec:circuit}

Consider a one-dimensional chain of $N$ qubits ($N$ even) with Hilbert space $\mathcal{H}=(\mathbb{C}^2)^{\otimes N}$ and Pauli operators $X_j, Y_j, Z_j$ acting on site $j\in\{1,\dots,N\}$. Through the Jordan-Wigner transformation~\cite{JordanWigner1928}, we associate two Majorana operators with each qubit,
\begin{equation}
    \gamma_{2j-1}=\Big(\prod_{m<j}Z_m\Big) X_j,
    \quad
    \gamma_{2j}=\Big(\prod_{m<j}Z_m\Big) Y_j \, ,
    \label{eq:JW}
\end{equation}
satisfying the anticommutation relations $\{\gamma_\mu,\gamma_\nu\}=2\delta_{\mu\nu}$ for $\mu,\nu\in\{1,\dots,2N\}$. The local parity on site $j$ is $Z_j=-\im\gamma_{2j-1}\gamma_{2j}$, and the total fermion parity of the chain is $\prod_{j=1}^N Z_j$.

The dynamics is generated by a brickwork circuit of nearest-neighbor two-qubit gates [Fig.~\ref{fig:schematic}(a)]. Discrete time $t$ counts single layers of disjoint gates, so that the total evolution operator reads $U(t)=\mathcal{U}_t\cdots \mathcal{U}_2 \mathcal{U}_1$, where each layer is
\begin{equation}
    \mathcal{U}_\tau =
    \begin{cases}
        \displaystyle\bigotimes_{j=1}^{N/2} U_{2j-1,2j}, & \tau\text{ odd}, \\[10pt]
        \displaystyle\bigotimes_{j=1}^{N/2-1} U_{2j,2j+1}, & \tau\text{ even},
    \end{cases}
    \label{eq:brickwork}
\end{equation}
under open boundary conditions (unless stated otherwise), with even layers acting trivially on the boundary sites $1$ and $N$. Each gate acts on the nearest-neighbor bond $(j,j+1)$, whose four Majorana modes $\mathcal{B}_{j,j+1}=\{2j-1,2j,2j+1,2j+2\}$ we call a \emph{block}. Here all two-qubit gates $U_{j,j+1}$ across different bonds and layers are independently and identically distributed, each drawn from two types.

With probability $1-q$, $U_{j,j+1}=U^{\mathrm{CM}}_{j,j+1}$ is a random \emph{Clifford matchgate}. Recall that a general parity-preserving two-qubit matchgate (fermionic Gaussian unitary) acting on bond $(j,j+1)$ has the quadratic Majorana form (induced by $h^T=-h\in\mathbb{R}^{4\times 4}$),
\begin{equation}
    U^{\mathrm{G}}_{j,j+1}=\exp\!\left(-\frac{1}{4}\sum_{\mu,\nu=2j-1}^{2j+2} h_{\mu\nu}\,\gamma_\mu\gamma_\nu\right),
    \label{eq:matchgate_def}
\end{equation}
which rotates the four Majorana operators of the block linearly, $U^{\mathrm{G}}_{j,j+1}\,\gamma_\mu\,U^{\mathrm{G}\,\dagger}_{j,j+1}=\sum_{\nu=2j-1}^{2j+2} O_{\mu\nu}\,\gamma_\nu$, with $O=e^h\in\mathrm{SO}(4)$. Requiring $U^{\mathrm{G}}_{j,j+1}$ to belong also to the Clifford group constrains it to map each Majorana (a Pauli string) to a single Majorana up to a sign, restricting $O$ to the signed permutation matrices of unit determinant~\cite{Wan2023}. In other words, Clifford matchgates are generated by the elementary $\pi/2$ Majorana rotations $B_{\mu\nu}=\exp(\frac{\pi}{4}\gamma_\mu\gamma_\nu)=\frac{1}{\sqrt{2}}(1+\gamma_\mu\gamma_\nu)$ ($\mu\neq\nu\in\mathcal{B}_{j,j+1}$), and act on $\mu\in\mathcal{B}_{j,j+1}$ as
\begin{equation}
    U^{\mathrm{CM}}_{j,j+1}\,\gamma_{\mu}\,U^{\mathrm{CM}\,\dagger}_{j,j+1}=s_\mu\,\gamma_{\sigma(\mu)},\quad s_\mu\in\{\pm 1\},
    \label{eq:signed_permutation}
\end{equation}
where $\sigma$ is a permutation of $\mathcal{B}_{j,j+1}$ satisfying $\mathrm{sgn}(\sigma)\prod_{\mu\in\mathcal{B}_{j,j+1}}s_\mu=1$. Up to global phases, these generate a finite group of $192$ parity-preserving unitaries acting on two sites, from which $U^{\mathrm{CM}}_{j,j+1}$ is sampled uniformly.

With probability $q$, $U_{j,j+1}=D^{(\theta)}_{j,j+1}$ (denoted $D_\theta$ when the bond is understood) is instead a \emph{doping gate} from the one-parameter family of $ZZ$-rotated fSWAP gates,
\begin{equation}
    D^{(\theta)}_{j,j+1} = \mathrm{fSWAP}_{j,j+1}\,e^{\im\theta Z_j Z_{j+1}} = \mathrm{fSWAP}_{j,j+1}\,e^{-\im\theta P_{j,j+1}},
    \label{eq:Dtheta}
\end{equation}
with $\theta\in[0,\pi/4]$. Here $P_{j,j+1}=\gamma_{2j-1}\gamma_{2j}\gamma_{2j+1}\gamma_{2j+2}=-Z_j Z_{j+1}$ is the block parity. The gate $\mathrm{fSWAP}_{j,j+1}=\mathrm{SWAP}_{j,j+1}\cdot\mathrm{CZ}_{j,j+1}$ is the fermionic exchange, which is itself a Clifford matchgate swapping $\gamma_{2j-1}\leftrightarrow\gamma_{2j+1}$ and $\gamma_{2j}\leftrightarrow\gamma_{2j+2}$. At $\theta=0$ one recovers the Gaussian exchange $D^{(0)}_{j,j+1}=\mathrm{fSWAP}_{j,j+1}$. At $\theta=\pi/4$, instead, one obtains $D^{(\pi/4)}_{j,j+1}=e^{-\im\pi/4}\,\mathrm{SWAP}_{j,j+1}\,e^{\im\pi(Z_j+Z_{j+1})/4}$, which coincides with $\mathrm{SWAP}_{j,j+1}$ up to single-qubit Clifford matchgates and a global phase. Both gate types conserve total fermion parity. For any $\theta>0$, however, $D_\theta$ is non-Gaussian because its generator $P_{j,j+1}$ is quartic in the Majorana operators. We will discuss separately two doping frameworks. At $\theta=\pi/4$ (cf. Sec.~\ref{sec:swap}), doping breaks Gaussianity while preserving the Clifford structure, and thus injects no magic. For $0<\theta<\pi/4$ (Sec.~\ref{sec:partial}), $D_\theta$ breaks both Gaussianity and the Clifford property, generating non-Gaussianity and magic simultaneously.

To gain analytical control over the crossover between free and interacting dynamics, we dilute the doping probability with system size as $q=\eta/N^\beta$. Tuning $\beta$ interpolates between an extensive ($\beta=0$), a subextensive ($0<\beta<1$), and an intensive ($\beta=1$) number of doping gates per layer, while our analytical results focus mainly on the \emph{dilute scaling limit} ($N\to\infty$, $q\to 0$ with $\beta>0$). In the following, we consider circuits initialized in the product state $|\psi_0\rangle=|0\rangle^{\otimes N}$, yielding the evolved state $|\psi(t)\rangle=U(t)|\psi_0\rangle$, and denote averages over random circuit realizations by $\E[\cdots]$. Starting from $|\psi_0\rangle$, the undoped circuit ($q=0$) keeps the state both fermionic Gaussian and stabilizer at all times, whereas doping takes it progressively out of these free sets. As this model is the baseline of the statistical-mechanics description, we outline it in Sec.~\ref{sec:undoped}.

\subsection{Quantum resources}
\label{sec:resources}

Throughout this work, we consider exclusively three quantum resources of the evolved pure state $|\psi(t)\rangle$, each defined relative to a distinct class of free states: fermionic non-Gaussianity, participation entropy (coherence), and bipartite entanglement.

\emph{Fermionic non-Gaussianity.} Fermionic non-Gaussianity is the resource defined with respect to fermionic Gaussian states as free states. A Gaussian state is completely encoded in its two-point correlations via Wick's theorem, namely in the $2N\times 2N$ real antisymmetric covariance matrix $\Gamma_{\mu\nu}=-\frac{\im}{2}\langle\psi|[\gamma_\mu,\gamma_\nu]|\psi\rangle$. Remarkably, for pure states of fixed fermion parity, the same covariance matrix also quantifies departures from Gaussianity. Any real antisymmetric matrix $\Gamma$ can be brought by a real orthogonal transformation into $2\times 2$ blocks $\bigl(\begin{smallmatrix}0&\lambda_j\\-\lambda_j&0\end{smallmatrix}\bigr)$, where $\lambda_j\in[0,1]$ are its Williamson eigenvalues~\cite{Williamson1936,Zumino1962} (equivalently, $\lambda_j^2$ are the doubly degenerate eigenvalues of $\Gamma^T\Gamma=-\Gamma^2$). A pure state is Gaussian if and only if this spectrum is flat, $\lambda_j=1$ for all $j$ ($\Gamma^T\Gamma=\Id$). Deviations from flatness are quantified by the fermionic antiflatness (FAF) of order $k\ge 1$~\cite{Sierant2025,Turkeshi2026Williamson},
\begin{equation}
    F_k=N-\frac{1}{2}\,\mathrm{tr}\big[\big(\Gamma^{T}\Gamma\big)^{k}\big]=\sum_{j=1}^{N}\big(1-\lambda_j^{2k}\big).
    \label{eq:FAF_def}
\end{equation}
By construction, $F_k\in[0,N]$ vanishes if and only if $|\psi\rangle$ is Gaussian, is invariant under matchgates, and defines a strong monotone for fermionic non-Gaussianity under Gaussian protocols~\cite{Turkeshi2026Williamson}. Because it relies only on two-point Majorana correlations, FAF is efficiently computable in many-body systems~\cite{Sierant2025,Falcao2026,tarabunga2026computable} and admits direct experimental tests and witnesses, as recently demonstrated on superconducting quantum hardware~\cite{Haug2026FAF} (see also Refs.~\cite{Tarabunga2026Bell,Lakkaraju2026}).

\emph{Participation entropy and anticoncentration.} Here the free states are states diagonal in a fixed reference basis (which, for pure states, are the computational basis states $\{|x\rangle\}$), and the underlying resource is quantum coherence~\cite{Baumgratz2014,Streltsov2017}. Essentially, it measures how broadly $|\psi\rangle$ is superposed across Hilbert space in the chosen basis. Writing the outcome probabilities $p_x=|\langle x|\psi\rangle|^2$, we quantify this Fock-space delocalization via the participation entropy~\cite{Luitz2014,Mace2019,TurkeshiSierant2024,Claeys2025}
\begin{equation}
    \SP=-\sum_x p_x\log_2 p_x,\qquad p_x=|\langle x|\psi\rangle|^2,
    \label{eq:SP_def}
\end{equation}
which for pure states coincides with the relative entropy of coherence in the computational basis~\cite{Baumgratz2014,Streltsov2017}. A state is said to be \emph{anticoncentrated} when it is spread with comparable weights over a finite fraction of the computational basis. In particular, defining the inverse participation ratio (IPR) $\mathcal{I}=\sum_x p_x^2$~\cite{Luitz2014,Mace2019,Backer2019,DeTomasi2020,TurkeshiSierant2024}, this corresponds to asking $2^N \mathcal{I} = O(1)$. This is the case, for example, for typical or Haar-random quantum states, which satisfy $2^N\E[\mathcal{I}] \simeq 1$ (for large $N$).
Stabilizer states are always equal-weight superpositions of $2^{N-n_Z}$ computational basis states, where the \emph{deficit} $n_Z$ counts the independent stabilizers that are products of the $Z_j$ only. Hence, for these states
\begin{equation}
    \SP=N-n_Z,\qquad \mathcal{I}=2^{-\SP} \, .
    \label{eq:SP_nZ}
\end{equation}

\emph{Entanglement.} Given a bipartition into a contiguous segment $A$ of $a$ qubits and its complement $B$, the free states are the separable product states $|\psi_A\rangle\otimes|\psi_B\rangle$, and bipartite entanglement quantifies quantum correlations across the cut~\cite{Amico2008,Horodecki2009,CalabreseCardy2009,Laflorencie2016}. Whereas coherence depends on the choice of reference basis, for pure states entanglement captures its basis-independent part: minimizing the participation entropy (relative entropy of coherence) over all local product bases of $A$ and $B$ yields the von Neumann entanglement entropy, attained in the Schmidt basis~\cite{Streltsov2017}. In terms of the reduced density matrix $\rho_A=\mathrm{tr}_B|\psi\rangle\langle\psi|$, we quantify bipartite entanglement via the von Neumann entropy $S_A$ and the R\'enyi entropies $S_\alpha(A)$ of order $\alpha$, measured in bits,
\begin{equation}
\begin{aligned}
    S_A&=-\mathrm{tr}\big(\rho_A\log_2\rho_A\big) \, ,\\
    S_\alpha(A)&=\frac{1}{1-\alpha}\log_2\mathrm{tr}\big(\rho_A^{\alpha}\big) \, .
\end{aligned}
    \label{eq:entropy_def}
\end{equation}
The von Neumann entropy is recovered in the limit $\alpha\to 1$, whereas $\alpha=2$ gives the R\'enyi-2 entropy $S_2(A)=-\log_2 P_A$ in terms of the subsystem purity $P_A=\mathrm{tr}(\rho_A^2)$. For stabilizer states, all nonzero eigenvalues of $\rho_A$ are equal, so $S_\alpha(A)=S_A$ for every $\alpha$. In Sec.~\ref{sec:partial}, where $D_\theta$ breaks the stabilizer property, we focus on $S_2(A)$.

\section{Undoped Clifford matchgates}
\label{sec:undoped}

In this section, we review the undoped limit ($q=0$) of random Clifford matchgates, which serves as the analytical baseline for the rest of our study. We first introduce its exact mapping to an \emph{arc model} (Sec.~\ref{sec:arc_model}), and then summarize the resulting behavior of entanglement and participation entropy (Sec.~\ref{sec:undoped_resources}).

\subsection{Arc model}
\label{sec:arc_model}

The initial state $|\psi_0\rangle=|0\rangle^{\otimes N}$ is the unique common $+1$ eigenstate of the $N$ mutually commuting stabilizer generators $g_j=Z_j=-\im\gamma_{2j-1}\gamma_{2j}$ ($j=1,\dots,N$). Its density matrix can therefore be written as the product of projectors onto these generators,
\begin{equation}
    \rho_0 = |\psi_0\rangle\langle\psi_0| = \prod_{j=1}^{N}\frac{\Id+g_j}{2} \, .
    \label{eq:stab_proj}
\end{equation}
Under unitary evolution $U(t)$, the state becomes $\rho(t)=U(t)\rho_0 U^\dagger(t)=\prod_{j=1}^{N}[\Id+g_j(t)]/2$, so it is completely specified by the $N$ evolved generators $g_j(t)=U(t)g_j U^\dagger(t)$. Each two-qubit Clifford matchgate $U^{\mathrm{CM}}_{j,j+1}$ acts as a local signed permutation of the four Majoranas in its block [Eq.~\eqref{eq:signed_permutation}]. 

Layer by layer, these permutations compose, so that each Majorana, and hence each arc endpoint, moves along the chain. In particular, the generators evolve into nonlocal Majorana bilinears of the form $g_j(t)=\pm\im\gamma_{\mu_j}\gamma_{\nu_j}$. As these generators spread, the state develops entanglement and coherence, yet it remains a Gaussian stabilizer state (an \emph{arc state}) at all times.

While this Clifford evolution can already be simulated efficiently via the Gottesman-Knill theorem~\cite{Gottesman1998,Aaronson2004}, Clifford matchgates admit an even simpler and pictorially transparent description through an exact graphical mapping to an \emph{arc model}~\cite{Paviglianiti2025}. In this representation, each Majorana mode $\mu\in\{1,\dots,2N\}$ is drawn as a vertex, and the state is represented by a set of $N$ \emph{arcs}, one for each generator $g_j(t)$, connecting the two Majorana vertices $\mu_j$ and $\nu_j$. Each Clifford matchgate corresponds to a four-strand permutation diagram implementing $\sigma$, and acts on the state by composing its diagram with the current arc configuration [Fig.~\ref{fig:schematic}(b)]. All properties of $|\psi(t)\rangle$ can thus be accessed directly by tracking the endpoints of the arcs (together with their signs, whenever needed).

Because the Clifford matchgates $U^{\mathrm{CM}}_{j,j+1}$ are sampled uniformly from the signed permutations (cf. Sec.~\ref{sec:circuit}), a single Majorana mode jumps randomly to the left or right neighboring block at each layer (or stays in place), performing a diffusive random walk on the chain. For a Majorana initialized at vertex $x_0\in\{1,\dots,2N\}$ at $t=0$, the probability of finding it at Majorana coordinate $x$ after $t\gg 1$ layers approaches the bulk Gaussian distribution~\cite{Paviglianiti2025}
\begin{equation}
    P_t(x|x_0) \simeq \frac{1}{\sqrt{8\pi t}}\exp\!\left[-\frac{(x-x_0)^2}{8t}\right],
    \label{eq:majorana_distribution}
\end{equation}
corresponding to a single-endpoint variance of $4t$ in Majorana units.

\subsection{Entanglement and participation entropies}
\label{sec:undoped_resources}

While fermionic non-Gaussianity vanishes identically at $q=0$, the arc model yields direct predictions for both bipartite entanglement and participation entropy.

\emph{Entanglement.} Consider a contiguous segment $A$ of $a$ qubits (containing $2a$ Majorana modes), and let $n_{\rm cross}$ denote the number of arcs that cross the bipartition cut. Each arc lying entirely inside $A$ contributes one stabilizer supported in $A$, whereas each crossing arc contributes half a bit, so the entanglement entropy of an arc state reads $S_A=n_{\rm cross}/2$ [Fig.~\ref{fig:schematic}(b)]~\cite{Paviglianiti2025}. For the half-chain bipartition ($a=N/2$), we denote the circuit-averaged undoped entanglement by $G(t)\equiv\E[S_{N/2}(t)]_{q=0}$. Using Eq.~\eqref{eq:majorana_distribution}, $G(t)$ grows diffusively as $G(t)\simeq\sqrt{t/\pi}$ for $1\ll t\ll N^2$~\cite{Paviglianiti2025}. At late times ($t\gg N^2$), random matchgates sample uniformly over all pairings of the $2N$ Majoranas, and the entropy saturates to the exact value $N^2/[2(2N-1)]=N/4+1/8+O(N^{-1})$.

\begin{figure*}[t]
    \centering
    \includegraphics[width=\textwidth]{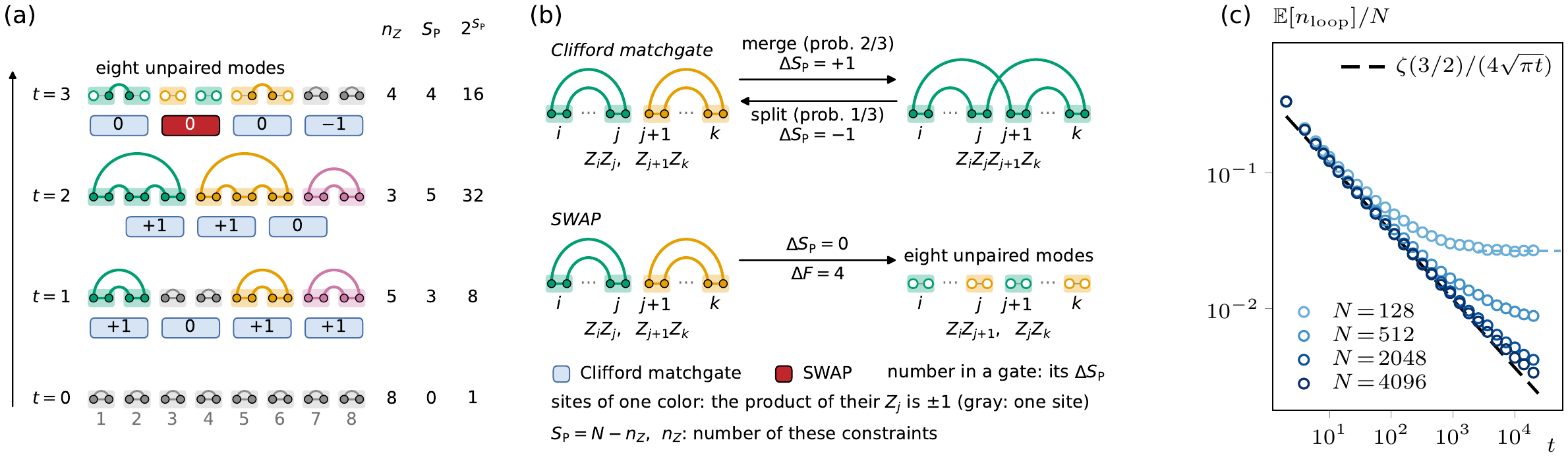}
    \caption{\textbf{Evolution of the participation entropy in the arc picture}. \textbf{(a)}~Example for $N=8$ qubits. Dots are Majorana modes, while gray boxes represent the on-site links $(2j-1,2j)$. Gate labels indicate the change $\Delta\SP\in\{0,\pm1\}$ of the participation entropy, with $+1$ ($-1$) when two loops merge (a loop splits). 
    Arcs and on-site links belonging to the same closed loop share a color.
    In layer~3, the SWAP (red) leaves $\SP$ unchanged but creates eight unpaired modes (open circles), which open two loops without reducing $n_Z$. The columns on the right report $n_Z$, $\SP=N-n_Z$, and the support size $2^{\SP}$.
    \textbf{(b)}~A Clifford matchgate acting across two loops merges them with probability $2/3$ ($\Delta\SP=+1$), whereas acting within one loop splits it with probability $1/3$ ($\Delta\SP=-1$). A SWAP gate acting on four distinct arcs gives $\Delta F=4$ and $\Delta\SP=0$. \textbf{(c)}~Loop density $\E[\nloop]/N$ ($=\E[n_Z]/N$) of the undoped circuit ($q=0$, open chain) for $N=128$, $512$, $2048$, and $4096$, compared with the intermediate-time law $\zeta(3/2)/(4\sqrt{\pi t})$ of Eq.~\eqref{eq:loop_density} (black dashed line).}
    \label{fig:loops}
\end{figure*}

\emph{Participation entropy and lack of anticoncentration.} Following Ref.~\cite{lami2026fermionicporterthomasstatisticsemergence}, the participation entropy is determined by the deficit $n_Z$ in Eq.~\eqref{eq:SP_nZ}. For an arc state, we close the arc diagram by adding the $N$ local arcs joining $(2j-1,2j)$ for $j=1,\dots,N$, representing the site parities $Z_j=-\im\gamma_{2j-1}\gamma_{2j}$ [Fig.~\ref{fig:loops}(a) and (b)]. Every Majorana vertex then has degree two, so the diagram splits into $\nloop$ disjoint closed loops. Taking the product of the arc bilinears along any loop gives the product of $Z_j$ over the sites on that loop, which is a diagonal stabilizer in the computational basis. Conversely, every diagonal stabilizer is generated in this way, giving $n_Z=\nloop$ exactly~\cite{lami2026fermionicporterthomasstatisticsemergence}.

At intermediate times ($t\gg 1$), starting from a Majorana mode on site $j$ and alternating arcs with local arcs, the loop closes after $\ell$ arcs if the $\ell$-th arc terminates on the partner mode of site $j$. Treating the two endpoints of each arc as independent yields an arc displacement of variance $8t$ in Majorana units, i.e., the convolution of two copies of Eq.~\eqref{eq:majorana_distribution}. For short loops ($\ell\ll t$), neglecting prior self-intersections and treating successive arcs as independent, the walk has variance $8t\ell$ in Majorana units and lands on the partner vertex of the starting mode with probability $\simeq (16\pi t\ell)^{-1/2}$. Writing $\nloop=\sum_{j=1}^N 1/\ell(j)$, where $\ell(j)$ is the number of sites in the loop through site $j$, one obtains~\cite{lami2026fermionicporterthomasstatisticsemergence}
\begin{equation}
    \frac{\E[\nloop]}{N}\simeq\sum_{\ell\ge 1}\frac{1}{\ell}\frac{1}{\sqrt{16\pi t\ell}}=\frac{\zeta(3/2)}{4\sqrt{\pi t}} \, ,
    \label{eq:loop_density}
\end{equation}
valid for $1\ll t\ll (N/\ln N)^2$. At late times ($t\gg N^2$), the arcs approach a uniformly random perfect matching of the $2N$ Majoranas, yielding~\cite{lami2026fermionicporterthomasstatisticsemergence}
\begin{equation}
    \E[\nloop]\simeq\frac{1}{2}\ln N+\ln 2+\frac{\gamma_{\rm E}}{2},
    \quad
    2^N\E[\mathcal{I}]\simeq\sqrt{\pi N},
    \label{eq:loops_late}
\end{equation}
with $\gamma_{\rm E}$ the Euler-Mascheroni constant.\footnote{Although $\mathcal{I}=2^{-\SP}$ holds identically for each stabilizer realization, Jensen's inequality gives $\E[\mathcal{I}]>2^{-\E[\SP]}$ whenever $\SP$ fluctuates across realizations.} Undoped Clifford matchgates therefore fail to anticoncentrate: the deficit grows logarithmically with $N$, the normalized IPR $2^N\E[\mathcal{I}]$ diverges algebraically as $\sqrt{\pi N}$, and the state occupies on average only a vanishing fraction $\sim N^{-1/4}$ of the Fock states in its parity sector~\cite{lami2026fermionicporterthomasstatisticsemergence}. 
Figure~\ref{fig:loops}(c) confirms both regimes: for $N=4096$ the loop density follows Eq.~\eqref{eq:loop_density}, while for $N=128$ it saturates at the exact random-matching value $\E[\nloop]=\sum_{k=1}^{N}(2k-1)^{-1}$.

\section{SWAP doping}
\label{sec:swap}

We now increase the complexity of the dynamics by breaking the fermionic Gaussian structure through $\mathrm{SWAP}$ doping at rate $q=\eta/N^\beta$, corresponding to the maximally non-Gaussian Clifford point $\theta=\pi/4$ of Eq.~\eqref{eq:Dtheta}. These gates inject non-Gaussianity by allowing the stabilizer generators to evolve into \emph{multiplets} (or \emph{blobs}) of Majorana modes rather than simple pairs, perturbing the arc model of Sec.~\ref{sec:undoped}. Because $\mathrm{SWAP}$ gates belong to the Clifford group, however, the dynamics remains classically tractable within the stabilizer formalism. In the following, we extend the arc picture to an exact \emph{colored Majorana model} (Sec.~\ref{sec:multiplet}), and use it to derive the growth of fermionic non-Gaussianity (Sec.~\ref{sec:growth}), the equilibration of the participation entropy and anticoncentration (Sec.~\ref{sec:participation}), and the non-Gaussian bound and ballistic growth of bipartite entanglement (Sec.~\ref{sec:entanglement}).

\subsection{Colored Majorana model}
\label{sec:multiplet}

Under $\mathrm{SWAP}$ doping, the evolved state remains a stabilizer state of the form $\rho(t)=\prod_{j=1}^{N}[\Id+g_j(t)]/2$ [Eq.~\eqref{eq:stab_proj}]. Unlike the undoped Clifford-matchgate limit of Sec.~\ref{sec:arc_model}, however, the $N$ independent generators $g_j$ are no longer restricted to Majorana bilinears. Because Pauli strings are in bijection (up to phases) with Majorana strings, each generator is now a general even-weight Majorana monomial, $g_j\propto \prod_{\mu=1}^{2N} \gamma_\mu^{M_{j\mu}}$, encoded by an $N\times 2N$ binary matrix $M$ with $M_{j\mu}=1$ if $\gamma_\mu$ appears in $g_j$ and $M_{j\mu}=0$ otherwise. Let $\boldsymbol m_\mu\in\F_2^{N}$ be the $\mu$-th column of $M$, listing the generators that contain $\gamma_\mu$. Throughout the following, we refer to $\boldsymbol m_\mu$ as the \emph{color} of Majorana $\gamma_\mu$.

A general Majorana string $\prod_{\mu=1}^{2N}\gamma_\mu^{x_\mu}$ ($x\in\F_2^{2N}$) commutes with a generator $g_j$ if and only if it overlaps $g_j$ on an even number of modes. It is therefore proportional to a stabilizer if and only if it commutes with all $N$ generators, which reads $Mx=0 \pmod 2$, or equivalently $\bigoplus_{\mu:\,x_\mu=1}\boldsymbol{m}_\mu=\mathbf{0}$ (with even weight of $x$ enforced automatically because total fermion parity is a stabilizer). In particular, a bilinear $\pm\im\gamma_\mu\gamma_\nu$ belongs to the stabilizer group precisely when the two modes share the same color, $\boldsymbol{m}_\mu = \boldsymbol{m}_\nu$. Note that no color can vanish or appear three times: having $\boldsymbol{m}_\mu = \boldsymbol{m}_\nu = \boldsymbol{m}_\lambda$ would make both $\pm\im\gamma_\mu\gamma_\nu$ and $\pm\im\gamma_\mu\gamma_\lambda$ stabilizers, which is impossible because they anticommute. Each Majorana mode is therefore either paired with a unique partner of the same color (connected by an arc representing $\pm\im\gamma_\mu\gamma_\nu$), or \emph{unpaired}, in which case it appears only in stabilizers of weight greater than two.

When all Majoranas are paired, we recover the Gaussian arc model of Sec.~\ref{sec:undoped}. We note that the choice of generators of a stabilizer state is not unique and can always be changed via $M\mapsto AM$ with an invertible matrix $A$ over $\F_2$. Although this transformation relabels the individual colors, it preserves all equalities among them and thus leaves the pairing structure invariant.

Both gate types act simply on the colors. A Clifford matchgate $U^{\mathrm{CM}}_{j,j+1}$ permutes the four Majoranas of its block $\mathcal{B}_{j,j+1}$, exchanging their colors without mixing them and widening or shortening arcs by moving their endpoints. A $\mathrm{SWAP}_{j,j+1}$ gate exchanges the Pauli operators $P_j\leftrightarrow P_{j+1}$ for $P\in\{X,Y,Z\}$. Relabeling the four Majoranas of the block $\mathcal{B}_{j,j+1}$ as $\{\gamma_1,\gamma_2,\gamma_3,\gamma_4\}$ for brevity, Eq.~\eqref{eq:JW} yields
\begin{equation}
\begin{aligned}
    \gamma_1&\mapsto -\im\gamma_1\gamma_2\gamma_3, &\quad \gamma_2&\mapsto -\im\gamma_1\gamma_2\gamma_4,\\
    \gamma_3&\mapsto -\im\gamma_1\gamma_3\gamma_4, &\quad \gamma_4&\mapsto -\im\gamma_2\gamma_3\gamma_4.
\end{aligned}
    \label{eq:swap_action}
\end{equation}
Accordingly, the Majorana colors update modulo $2$ as
\begin{equation}
\begin{aligned}
    \boldsymbol m_1&\mapsto \boldsymbol m_1\oplus\boldsymbol m_2\oplus\boldsymbol m_3, &\quad \boldsymbol m_2 & \mapsto \boldsymbol m_1\oplus\boldsymbol m_2\oplus\boldsymbol m_4,\\
    \boldsymbol m_3&\mapsto \boldsymbol m_1\oplus\boldsymbol m_3\oplus\boldsymbol m_4, &\quad \boldsymbol m_4&\mapsto \boldsymbol m_2\oplus\boldsymbol m_3\oplus\boldsymbol m_4,
\end{aligned}
    \label{eq:swap_update}
\end{equation}
which mixes colors and can unpair Majoranas initially connected by an arc.

Within this picture, fermionic non-Gaussianity simply counts the unpaired Majoranas. For any stabilizer state, $\Gamma_{\mu\nu}=\pm 1$ if $\gamma_\mu$ and $\gamma_\nu$ are paired and $\Gamma_{\mu\nu}=0$ otherwise, so $\Gamma^T\Gamma$ is the projector onto the paired modes. Equation~\eqref{eq:FAF_def} therefore reduces to
\begin{equation}
    F_k = N-n_{\rm arc} \, ,
    \label{eq:SNG_def}
\end{equation}
for every $k\ge 1$, where $n_{\rm arc}$ is the number of surviving arcs. Since all orders of the FAF coincide, we drop the index and write $F\equiv F_1$ in the following.

By Eq.~\eqref{eq:swap_update}, if a block contains an internal arc, a $\mathrm{SWAP}$ gate only moves the colors within the block: the internal arc survives and the other two colors keep their values, so that $\Delta F=0$. Changing $F$ thus requires all four colors in the block to be distinct, a configuration we call a \emph{quartet block}. On a Gaussian stabilizer state, the colors of the $N$ arcs are linearly independent, so that the new colors, each a sum of three of the original ones, match no other color. Then a $\mathrm{SWAP}$ on a quartet block cuts all four incident arcs and leaves eight unpaired modes, giving $\Delta F=4$ [Fig.~\ref{fig:schematic}(c), bottom].

\begin{figure*}[t]
    \centering
    \includegraphics{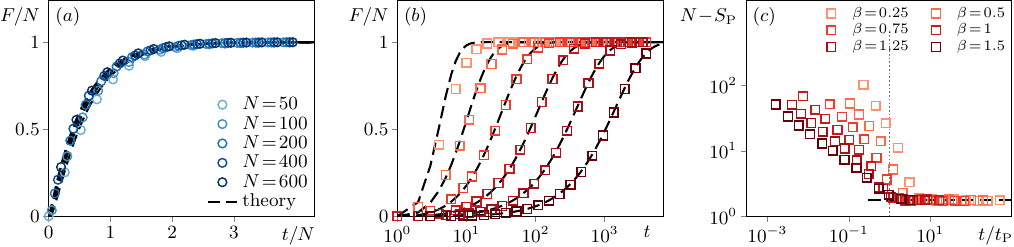}
    \caption{\textbf{Non-Gaussianity and participation entropy in $\mathrm{SWAP}$-doped Clifford matchgate circuits (open chain)}. \textbf{(a)}~Non-Gaussianity density $\E[F]/N$ at $q=1/N$ for $50\le N\le 600$ versus $t/N$. \textbf{(b)}~Non-Gaussianity density at $N=200$ for $0.25\le\beta\le 1.5$ ($q=N^{-\beta}$). Markers denote stabilizer simulations and black dashed lines the parameter-free prediction obtained by integrating Eq.~\eqref{eq:rho_diff_eq}. 
    \textbf{(c)}~Participation-entropy deficit $\E[N-\SP]$ at $N=200$ for the doped circuits of (b) (same colors) versus the rescaled time $t/t_{\rm P}$, with $t_{\rm P}=\frac{2-\beta}{4}\,\frac{\ln N}{q}$ the anticoncentration time scale of Eq.~\eqref{eq:tP_bound}. The vertical dotted line marks $t=t_{\rm P}$ and the horizontal dashed line the late-time value $1.7645$ of fixed-parity random stabilizer states [Eq.~\eqref{eq:nZ_gf_doped}].
    Averages in (b) and (c) are over $400$ trajectories, with statistical errors smaller than the markers.}
    \label{fig:growth}
\end{figure*}

\subsection{Growth of fermionic non-Gaussianity}
\label{sec:growth}

We now determine how rapidly $\mathrm{SWAP}$ doping injects fermionic non-Gaussianity into the circuit. Let $\rho_t \equiv \E[F(t)]/N$ denote the circuit-averaged non-Gaussianity density after $t$ layers. As established above, a $\mathrm{SWAP}$ gate can change $F$ only if the four Majoranas of its block have distinct colors, i.e., contain no internal arc. 
To find the average increment $\delta\rho_t$ per layer, let $a\in\{0,1,2\}$ be the number of complete internal arcs inside the four-Majorana block in the undoped circuit, prior to accounting for which arcs have already been broken. Any surviving arc has not yet been cut by a $\mathrm{SWAP}$ gate, so its endpoints follow the undoped diffusion of Sec.~\ref{sec:arc_model} with single-endpoint variance $4t$ [Eq.~\eqref{eq:majorana_distribution}] and relative-distance variance $8t$. For $t\gg 1$, any given pair of Majoranas in the block belongs to the same arc with probability $P_{\rm close}(t)=1/(4\sqrt{\pi t})+O(t^{-1})$. Since there are $\binom{4}{2}=6$ Majorana pairs in the block, up to $O(t^{-1})$ corrections we find $a=1$ with probability $6P_{\rm close}(t)=3/(2\sqrt{\pi t})$ and $a=0$ with probability $1-6P_{\rm close}(t)$, while $a=2$ enters only at $O(t^{-1})$.

Assuming in mean field that distinct arcs survive independently, each arc meeting the block is still unbroken at time $t$ with probability $p_t=1-\rho_t$, and has already been cut with probability $\rho_t=1-p_t$. We neglect rare events in which a $\mathrm{SWAP}$ gate pairs two previously unpaired modes back together, as these require fine-tuned cancellations between their colors. For $a=0$ (four distinct arcs entering the block), no internal arc can be present, so each surviving arc is cut by the $\mathrm{SWAP}$ gate and the mean increment of $F$ is $4p_t$. For $a=1$ (one internal arc and two external arcs), the $\mathrm{SWAP}$ gate acts nontrivially only if the internal arc has already been broken (probability $1-p_t$), in which case the two external arcs contribute on average $2p_t$, giving a mean increment $2p_t(1-p_t)$. Weighting by the block probabilities and multiplying by $q/2$ (the average number of $\mathrm{SWAP}$ gates per qubit in a single layer) yields
\begin{equation}
\begin{aligned}
    \delta\rho_t &= \frac{q}{2}\Big\{\big[1-6P_{\rm close}(t)\big]\,4p_t+6P_{\rm close}(t)\,2p_t(1-p_t)\Big\}\\
    &= 2q(1-\rho_t)\left[1-\frac{3}{4\sqrt{\pi t}}(2-\rho_t)\right] \, ,
\end{aligned}
    \label{eq:rho_diff_eq}
\end{equation}
valid up to corrections of $O(q^2)$ and $O(t^{-1})$, with every block probability strictly nonnegative for all $t\ge 1$ and $\rho_t\in[0,1]$.

Starting from $\rho_0=0$ (with $\delta\rho_0=0$, since every block initially hosts two local arcs), Eq.~\eqref{eq:rho_diff_eq} determines the full evolution via $\rho_t=\sum_{\tau=0}^{t-1}\delta\rho_\tau$. At early times ($1\ll t\ll 1/q$), where $\rho_t\ll 1$ and $\sum_{\tau=1}^{t-1}\tau^{-1/2}\simeq 2\sqrt{t}$, we obtain
\begin{equation}
    \rho_t \simeq 2q\left(t-\frac{3}{\sqrt{\pi}}\sqrt{t}\right).
    \label{eq:rho_early}
\end{equation}
The linear growth $2qt$ expected from independent $\mathrm{SWAP}$ gates is therefore reduced by a $\sqrt{t}$ correction, accounting for $\mathrm{SWAP}$ gates that act on blocks containing an internal arc and leave $F$ unchanged. Therefore, non-Gaussianity becomes extensive on the timescale
\begin{equation}
    t_{\rm NG}\sim\frac{1}{q}=\frac{N^{\beta}}{\eta},
    \label{eq:tNG}
\end{equation}
after which its growth slows down. At late times ($t\gg t_{\rm NG}$, $\rho_t\to 1$), Eq.~\eqref{eq:rho_diff_eq} simplifies to $\delta\rho_t\simeq 2q[1-3/(4\sqrt{\pi t})](1-\rho_t)$, giving the exponential relaxation
\begin{equation}
    1-\rho_t\sim \exp\!\left[-2q\left(t-\frac{3}{2\sqrt{\pi}}\sqrt{t}\right)\right],
    \label{eq:rho_late}
\end{equation}
delayed by the same diffusive $\sqrt{t}$ correction.

Integrating Eq.~\eqref{eq:rho_diff_eq} over discrete time produces a parameter-free prediction directly from the microscopic model. Figure~\ref{fig:growth}(a)--(b) compares this prediction against stabilizer simulations. The data at $q=1/N$ for $50\le N\le 600$ collapse cleanly onto the theoretical curve, and varying $\beta$ at $N=200$ confirms quantitative agreement throughout the dilute regime, with slight early-time overestimation only at dense doping ($\beta\le 0.5$), where rare $\mathrm{SWAP}$-induced re-pairings are no longer negligible.

\subsection{Participation entropy and anticoncentration}
\label{sec:participation}

Under $\mathrm{SWAP}$ doping, $\SP=N-n_Z$ [Eq.~\eqref{eq:SP_nZ}] still holds, but only part of the Majorana modes remain paired by arcs. Closing the arc diagram with the $N$ local arcs now yields both closed loops and open paths ending on unpaired modes. As in the undoped case (Sec.~\ref{sec:undoped_resources}), each closed loop produces a diagonal stabilizer (the product of $Z_j$ along the loop), so that
\begin{equation}
    n_Z\ge\nloop \, ,
    \label{eq:nZ_loops}
\end{equation}
with additional diagonal stabilizers possibly coming from combining open paths with higher-weight stabilizers on the unpaired modes. Note that a $\mathrm{SWAP}$ gate (and $D_\theta$, up to phases) merely permutes computational basis states and therefore does not change $\SP$ [Fig.~\ref{fig:loops}(a)--(b)]. In particular, participation entropy is still generated solely by matchgates, while doping acts indirectly by breaking the arcs into unpaired modes and lifting the loop constraints.

For any $q>0$, $\mathrm{SWAP}$ gates and Clifford matchgates generate the full parity-preserving Clifford group, so the late-time state ($t\to\infty$) approaches a uniformly random stabilizer state of fixed fermion parity~\cite{Trigueros2026}. Since total parity $\prod_{j=1}^N Z_j$ is always a diagonal stabilizer, the deficit splits as $n_Z=1+n_Z'$, where $n_Z'$ follows the known distribution of an unconstrained $(N-1)$-qubit random stabilizer state~\cite{TurkeshiSierant2024,Magni2025anticonc,Gross2021}. Its generating function reads
\begin{equation}
    \E\big[z^{n_Z}\big] = z \prod_{j=1}^{N-1}\frac{2^j+z}{2^j+1} \, ,
    \label{eq:nZ_gf_doped}
\end{equation}
from which every late-time statistic follows directly. Differentiating at $z=1$ gives $\E[n_Z]=1+\sum_{j=1}^{N-1}(2^j+1)^{-1}\simeq 1.7645$, while setting $z=1/2$ yields the mean occupied fraction $\E[2^{1-n_Z}]=\frac{2}{3}(1+2^{-N})$ of the $2^{N-1}$ basis states in the parity sector. Finally, evaluating at $z=2$ gives $2^N\E[\mathcal{I}]=\E[2^{n_Z}]=2^{N+1}/(2^{N-1}+1)$, matching the exact fixed-parity Haar average as expected from the unitary $3$-design property of the Clifford group~\cite{Webb2016,Zhu2017,Gross2021,Trigueros2026}.

To bound how fast anticoncentration can set in, we simply count the number of initial arcs that have not been touched by any SWAP gate and lie on a single site at time $t$. Each such arc is a closed loop by itself and contributes a stabilizer $Z_i$ (and different arcs lie on different sites, so that they contribute independent stabilizers). An arc whose endpoints never meet a SWAP gate evolves exactly as in the undoped circuit with the same matchgates. Since its two endpoints meet at most $2t$ gates up to time $t$, each replaced by a SWAP independently with probability $q$, this happens with probability at least $(1-q)^{2t}$. Hence
\begin{equation}
    \E[n_Z(t)]_q\;\ge\;(1-q)^{2t}\,\E[n_{\rm site}(t)]_0\;\simeq\;\frac{(1-q)^{2t}N}{4\sqrt{\pi t}} \, ,
    \label{eq:nZ_bound}
\end{equation}
where $n_{\rm site}$ is the number of single-site arcs and the subscripts denote the doping rate. The undoped average follows from the $\ell=1$ term of Eq.~\eqref{eq:loop_density}.

For dilute doping,  $q=\eta/N^\beta\ll1$, $(1-q)^{2t}\simeq e^{-2qt}$. At $t=C/q$, with $C$ fixed, the right-hand side of Eq.~\eqref{eq:nZ_bound} therefore scales as $N\sqrt{q}\propto N^{1-\beta/2}$, which diverges for $0\le\beta<2$; this means that the state is not anticoncentrated when the non-Gaussianity becomes extensive. Since $2^N\E[\mathcal{I}]=\E[2^{n_Z}]\ge 2^{\E[n_Z]}$ by Jensen's inequality, anticoncentration requires $\E[n_Z]=O(1)$, i.e.\ $e^{-2qt}N/\sqrt{t}=O(1)$ or equivalently
\begin{equation}
    2qt+\frac{1}{2}\ln t \;\ge\; \ln N - O(1) \, .
    \label{eq:tP_log}
\end{equation}
The solution is of order $t\sim\ln N/q$, for which $\frac12\ln t\simeq\frac{\beta}{2}\ln N$, and Eq.~\eqref{eq:tP_log} yields
\begin{equation}
    t\;\ge\;\Big[\frac{2-\beta}{4}-o(1)\Big]\,\frac{\ln N}{q} \, ,
    \label{eq:tP_bound}
\end{equation}
which is nontrivial for all $0\le\beta<2$. At this timescale, $qt\propto\ln N\gg 1$, so nearly all initial arcs have already encountered a $\mathrm{SWAP}$ gate before anticoncentration can set in. By the same survival argument, the total number of remaining arcs obeys $\E[n_{\rm arc}(t)]\ge N(1-q)^{2t}$, so full saturation of non-Gaussianity, $\E[F]=N-O(1)$, requires $t\ge[\frac{1}{2}-o(1)]\,q^{-1}\ln N$, in agreement with Eq.~\eqref{eq:rho_late}. Both equilibration bounds scale as $q^{-1}\ln N$ and parametrically exceed $t_{\rm NG}\sim 1/q$, though the smaller prefactor in Eq.~\eqref{eq:tP_bound} leaves open which of the two quantities equilibrates first.

Figure~\ref{fig:growth}(c) confirms the outlined phenomenology for $N=200$. 
Without doping, the deficit follows the algebraic decay of Eq.~\eqref{eq:loop_density} before saturating at the undoped plateau of Eq.~\eqref{eq:loops_late} [Fig.~\ref{fig:loops}(c)]. Under $\mathrm{SWAP}$ doping, the curves depart from this decay and relax to the fixed-parity random-stabilizer value across all values of $\beta$ considered. 
At denser doping ($\beta\le 0.5$), $\mathrm{SWAP}$ gates initially slow the decay because they leave $\SP$ unchanged. Indeed, in the first layer each of the $N/2$ gates preserves its two single-site stabilizers if it is a $\mathrm{SWAP}$ (probability $q$) and reduces them to $4/3$ on average if it is a matchgate [Fig.~\ref{fig:loops}(b)], yielding $\E[n_Z]=N(2+q)/3$. 

\begin{figure}[t]
    \centering
    \includegraphics[width=\columnwidth]{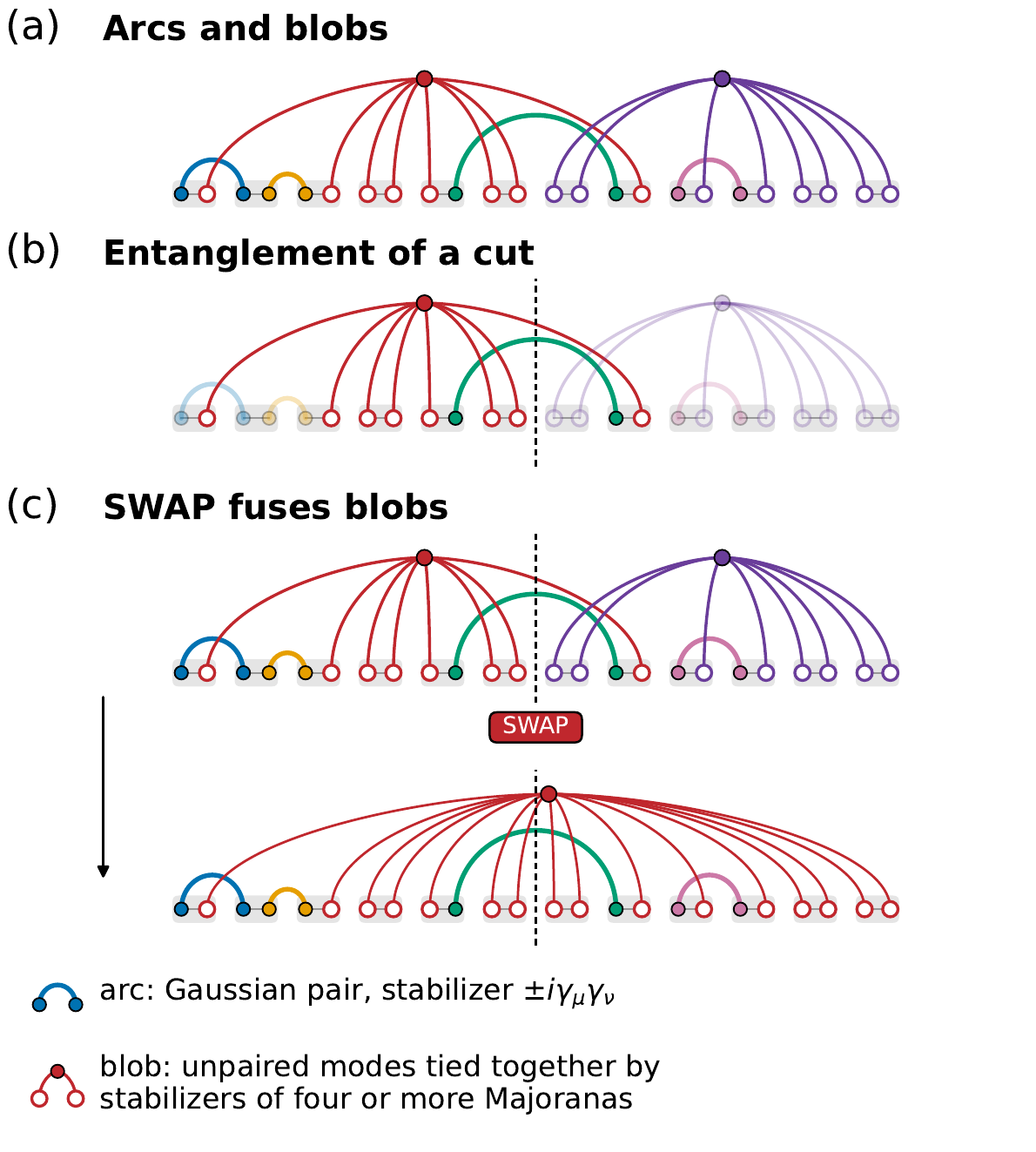}
    \caption{\textbf{Arcs, blobs, and the entanglement of a cut.} 
    \textbf{(a)}~Each gray box is a site with its two Majoranas. Paired Majoranas (filled dots) are joined by arcs, while the unpaired ones (open dots) form two blobs of eight modes, drawn as legs to a hub. \textbf{(b)}~Only the crossing arc and the blob that straddles the cut (dashed line) contribute to its entropy, $S_A=1$, while the rest is faded. \textbf{(c)}~A $\mathrm{SWAP}$ gate (red box) fuses the two blobs into one, which raises $S_A$ to $3$.}
    \label{fig:blobs}
\end{figure}

\begin{figure*}[t]
    \centering
    \includegraphics{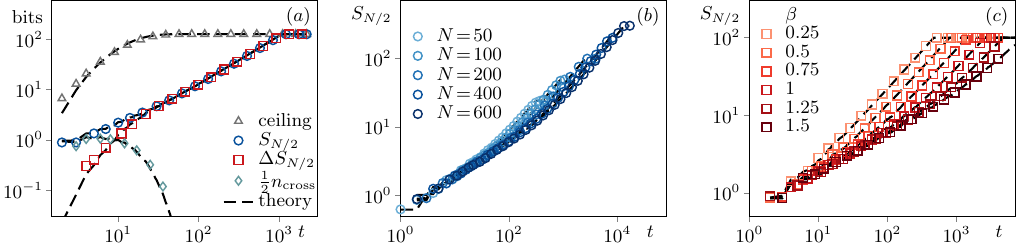}
    \caption{\textbf{Entanglement in $\mathrm{SWAP}$-doped Clifford matchgate circuits (open chain, half-chain cut)}. \textbf{(a)}~Half-chain entropy $S_{N/2}$ for $\beta=1/2$ and $N=256$, split via Eq.~\eqref{eq:entropy_decomposition} into the arc contribution $\tfrac{1}{2}n_{\rm cross}$ and blob excess $\Delta S_{N/2}$, alongside the ceiling $\tfrac{1}{2}(n_{\rm cross}+F)$ of Eq.~\eqref{eq:sandwich}. Black dashed lines denote Eq.~\eqref{eq:ceiling}, $(1-\rho_t)G(t)$, and Eq.~\eqref{eq:entropy_growth_law}. \textbf{(b)}~$\E[S_{N/2}]$ at $q=1/N$ for $50\le N\le 600$. \textbf{(c)}~$\E[S_{N/2}]$ at $N=200$ for $0.25\le\beta\le 1.5$. In (b) and (c), dashed lines show Eq.~\eqref{eq:entropy_growth_law} using $v_E(q)$ from Eq.~\eqref{eq:vE} with no parameter adjusted to these curves. Early-time steps occur because gates cross the cut only on every second layer, and entropy saturates at $\Sinf=N/2-0.850$. Averages are over $400$ trajectories, with statistical errors smaller than the markers.}
    \label{fig:entanglement}
\end{figure*}

\subsection{Entanglement bounded by non-Gaussianity}
\label{sec:entanglement}

We now turn to bipartite entanglement. For a stabilizer state, the entanglement entropy of a contiguous segment $A$ of $a$ qubits is $S_A=a-k_A$, where $k_A$ is the number of independent stabilizers supported inside $A$~\cite{Fattal2004,Hamma2005,AudenaertPlenio2005,Nahum2017}. As for the arcs in Sec.~\ref{sec:multiplet}, a Majorana string in $A$ is a stabilizer if and only if it commutes with all generators, i.e.\ if it is a linear relation among the $2a$ columns of $M$ in $A$; since $A$ is contiguous, such a string is also supported in $A$ as a qubit operator~\cite{Bravyi2005FLO,Surace2022}. Hence
\begin{equation}
    S_A=\operatorname{rank}_{\F_2}\!\big(M|_A\big)-a \, ,
    \label{eq:cut_rank}
\end{equation}
with $M|_A$ the restriction of $M$ to these columns.
The arc picture provides a simple interpretation of this entropy. Since every stabilizer contains both or neither endpoint of each arc, multiplying it by the arcs it contains leaves a stabilizer acting only on unpaired modes. Every stabilizer state is thus made of two kinds of independent pieces. The first are the arcs, each joining two modes through one stabilizer. The second are \emph{blobs}, which we define as the smallest groups of unpaired modes into which the state factorizes, each carrying its own stabilizers. A blob of $n_{\mathcal C}$ modes then carries $n_{\mathcal C}/2$ stabilizer (since this is the maximal number of independent commuting Majorana strings on $n_{\mathcal C}$ modes). For instance, a SWAP on a quartet block turns its four arcs into four stabilizers with four Majoranas each, which overlap on the block and tie the eight modes into a single blob [Fig.~\ref{fig:blobs}(a)].
Since arcs and blobs share no modes, their contributions to $S_A=a-k_A$ simply add, with each mode in $A$ counting as half a qubit. An arc inside or outside $A$ does not contribute, whereas an arc crossing the boundary contributes $\tfrac12$. A blob contributes half the number $u_{\mathcal C}^A$ of its modes in $A$, minus the number $k_{\mathcal C}^A$ of its stabilizers supported in $A$. This gives the exact decomposition
\begin{equation}
    S_A=\frac{1}{2}\,n_{\rm cross}+\Delta S_A,
    \qquad
    \Delta S_A=\sum_{\mathcal{C}}\Big(\frac{u_{\mathcal{C}}^A}{2}-k_{\mathcal{C}}^A\Big) ,
    \label{eq:entropy_decomposition}
\end{equation}
with $n_{\rm cross}$ the number of crossing arcs. The first term is the arc entropy of the undoped circuit (Sec.~\ref{sec:undoped_resources}), evaluated on the surviving arcs, and $\Delta S_A$ is the excess entanglement carried by blobs split by the cut [Fig.~\ref{fig:blobs}(b)].
We now bound the excess entanglement in terms of the FAF. Consider a blob $\mathcal{C}$ of $n_{\mathcal{C}}$ modes, whose $n_{\mathcal{C}}/2$ independent stabilizers form the rows of a binary matrix $M_{\mathcal{C}}$, and let $u_{\mathcal{C}}^A$ and $u_{\mathcal{C}}^B=n_{\mathcal{C}}-u_{\mathcal{C}}^A$ be the numbers of its modes in $A$ and in the complement $B$. Its contribution to Eq.~\eqref{eq:entropy_decomposition} is $s_{\mathcal{C}}(A)=\tfrac12u_{\mathcal{C}}^A-k_{\mathcal{C}}^A$. The rank of $M_{\mathcal{C}}|_A$ can be computed in two ways. Relations among its columns are blob stabilizers supported in $A$, whereas combinations of its rows vanishing on $A$ are blob stabilizers supported in $B$. Hence
\begin{equation}
    \operatorname{rank}_{\F_2}\!\big(M_{\mathcal{C}}|_A\big)=u_{\mathcal{C}}^A-k_{\mathcal{C}}^A=\frac{n_{\mathcal{C}}}{2}-k_{\mathcal{C}}^B \, ,
    \label{eq:blob_symmetry}
\end{equation}
which gives $s_{\mathcal{C}}(A)=s_{\mathcal{C}}(B)$, as expected for a pure state. Since $k_{\mathcal{C}}^A,k_{\mathcal{C}}^B\ge0$, it follows that $s_{\mathcal{C}}(A)\le\frac{1}{2}\min(u_{\mathcal{C}}^A,u_{\mathcal{C}}^B)$. Moreover, $s_{\mathcal{C}}(A)\ge0$, since $u_{\mathcal{C}}^A$ Majoranas host at most $u_{\mathcal{C}}^A/2$ independent commuting stabilizers. Summing over all blobs, with $u_A$ the number of unpaired modes in $A$ and $2F-u_A$ in $B$, we obtain
\begin{equation}
    0\;\le\;\Delta S_A\;\le\;\frac{1}{2}\min\big(u_A,\,2F-u_A\big)\;\le\;\frac{1}{2}\,F,
    \label{eq:bound}
\end{equation}
and therefore
\begin{equation}
    \frac{1}{2}\,n_{\rm cross}\;\le\;S_A\;\le\;\frac{1}{2}\,n_{\rm cross}+\frac{1}{2}\,F \, .
    \label{eq:sandwich}
\end{equation}
Equation~\eqref{eq:sandwich} has a simple meaning: each pair of unpaired Majoranas, i.e.\ each unit of $F$, adds at most half a bit of entanglement, no more than a single crossing arc.
Fermionic non-Gaussianity is needed to go beyond the Gaussian arc entropy, but by itself it does not guarantee a large entanglement. Indeed, any blob contained entirely on one side of the cut gives zero contribution to $\Delta S_A$, so the bound is approached only when blobs straddle the bipartition.

We now use Eq.~\eqref{eq:sandwich} to trace the evolution of the half-chain entropy $S_{N/2}(t)$ ($A=\{1,\dots,N/2\}$), which unfolds in three stages: early diffusive growth from arcs and isolated blobs, intermediate ballistic growth driven by blob fusion, and late-time saturation. Recall the undoped arc entropy $G(t)=\E[S_{N/2}(t)]_{q=0}$ from Sec.~\ref{sec:undoped_resources} and the density of unpaired Majoranas $\rho_t$ from Sec.~\ref{sec:growth}. Assuming arc survival is independent of arc length, surviving arcs contribute $(1-\rho_t)G(t)$, while Eq.~\eqref{eq:sandwich} sets the average entanglement ceiling
\begin{equation}
    S_{N/2}^{\rm max}(t)\simeq\big(1-\rho_t\big)\,G(t)+\frac{N}{2}\,\rho_t \, .
    \label{eq:ceiling}
\end{equation}
This ceiling becomes extensive already on the non-Gaussianity timescale $t_{\rm NG}\sim 1/q$ and approaches $N/2-O(1)$ on timescales $\sim q^{-1}\ln N$. Numerically, we observe that the entanglement entropy grows much more slowly than this upper bound [see Fig.~\ref{fig:entanglement}(a)]. As long as blobs remain isolated, each couple of unpaired Majoranas contributes only slightly more entanglement than a Gaussian arc: when averaging the entropy of an isolated eight-mode blob over the diffusive endpoint positions, we find that
\begin{equation}
    \Delta S_{N/2}(t)\simeq R\,\rho_t\,G(t) \, ,
    \label{eq:octet_core}
\end{equation}
where $R\simeq 1.2$ is an $O(1)$ enhancement factor. As a consequence, the total entanglement of surviving arcs and isolated blobs is given by $[1+(R-1)\rho_t]G(t)$, which remains diffusive even while the ceiling grows linearly.

To go beyond this result, we need to account for the fact that blobs do not remain isolated, but can fuse. A $\mathrm{SWAP}$ gate acting on unpaired modes of two distinct blobs merges them into a larger blob spanning a wider region [Fig.~\ref{fig:blobs}(c)]. In Fig.~\ref{fig:blobs}(c), this fusion leaves the arcs and $F$ unchanged, but the entanglement across the cut increases from $1$ to $3$ since fewer stabilizers of the merged blob fit inside $A$. Modeling repeated fusions as a ballistic front propagating at velocity $v_E(q)$ through the unpaired fraction of the Majoranas of the chain, $dS_{\rm fr}/dt=v_E(q)\rho_t$, gives
\begin{equation}
    S_{\rm fr}(t)=v_E(q)\int_0^t \rho_\tau\,d\tau \, .
    \label{eq:front}
\end{equation}
Numerically, $v_E(q)$ is independent of $N$ and scales as $\sqrt{q}$ at small $q$, as expected for diffusive Majorana motion interrupted by $\mathrm{SWAP}$ fusions at rate $q$. Across the range of values of $q$ studied, it is well fitted by
\begin{equation}
    v_E(q)=\frac{b\sqrt{q}}{1+\kappa\sqrt{q}},
    \qquad b\simeq 0.54,\quad \kappa\simeq 0.64 \, .
    \label{eq:vE}
\end{equation}

Combining the surviving arcs, isolated blobs, and the fusion front yields a unified description of the entanglement dynamics. 
Both Eqs.~\eqref{eq:octet_core} and~\eqref{eq:front} depend on the density $\rho_t$ coming from the same set of unpaired Majoranas. We merge the two contributions without extra free parameters through the interpolation $x+y-xy/(x+y)$, which reduces to the dominant term when the other is small.
Adding the contribution of surviving arcs $(1-\rho_t)G(t)$ and capping at the late-time random-state plateau $\Sinf$ gives
\begin{equation}
\begin{aligned}
    \E[S_{N/2}(t)]\simeq\min\bigg\{&\big(1-\rho_t\big)G(t)+R\,\rho_t\,G(t)+S_{\rm fr}(t)\\
    &-\frac{R\,\rho_t\,G(t)\,S_{\rm fr}(t)}{R\,\rho_t\,G(t)+S_{\rm fr}(t)},\;\Sinf\bigg\} \, .
\end{aligned}
    \label{eq:entropy_growth_law}
\end{equation}
Here $\Sinf\simeq N/2-0.85$ is the mean half-chain entropy of fixed-parity random stabilizer states~\cite{AudenaertPlenio2005,Dahlsten2006,SmithLeung2006,DahlstenOliveiraPlenio2007}. Once the arcs are depleted ($\rho\simeq 1$), the front dominates and entanglement grows linearly until it saturates on the timescale
\begin{equation}
    t_{\rm sat}\simeq\frac{N}{2v_E(q)}\simeq\frac{N^{1+\beta/2}}{2b\,\sqrt{\eta}}\qquad (q\ll 1) \, .
    \label{eq:tsat}
\end{equation}
Comparing this result with Eqs.~\eqref{eq:tNG} and~\eqref{eq:tP_bound} reveals a separation of timescales in the dilute regime ($0\le\beta<2$). Non-Gaussianity becomes extensive on $t_{\rm NG}\sim q^{-1}$, while both full non-Gaussianity saturation and the lower bound~\eqref{eq:tP_bound} on participation-entropy equilibration lie at scale $q^{-1}\ln N$ (by which time the entanglement ceiling already reaches $N/2-o(N)$ while $\E[S_{N/2}]=o(N)$). Entanglement saturation occurs on $t_{\rm sat}\propto N^{1+\beta/2}$, parametrically exceeding both $t_{\rm NG}$ and the $q^{-1}\ln N$ scale, whereas establishing a matching upper bound on participation-entropy equilibration remains open. Only extensive doping ($\beta=0$) maintains a finite entanglement velocity in the thermodynamic limit.

These three regimes are shown in Fig.~\ref{fig:entanglement}. In panel~(a), for $\beta=1/2$ and $N=256$, the arc contribution grows at short times and then disappears as arcs turn into blobs, whereas the ceiling $S_{N/2}^{\rm max}$ reaches its plateau long before $S_{N/2}$ does. In panels~(b) and~(c), Eq.~\eqref{eq:entropy_growth_law} matches the stabilizer simulations for all system sizes $N$ and exponents $\beta$, from early diffusive growth to the linear regime and the final saturation at $\Sinf$.

\section{\texorpdfstring{$ZZ$-rotated {$\mathrm{f}$}SWAP gates}{ZZ-rotated {f}SWAP gates}}
\label{sec:partial}

We finally move off the Clifford manifold by considering $ZZ$-rotated $\mathrm{fSWAP}$ gates $D_\theta=\mathrm{fSWAP}\,e^{-\im\theta P}$ (Sec.~\ref{sec:circuit}) with $0<\theta<\pi/4$, which generate both nonstabilizerness and fermionic non-Gaussianity. Because the state is no longer a stabilizer state, the FAFs $F_k$ of different orders no longer coincide, and we focus on $F\equiv F_1=N-\sum_{\mu<\nu}\Gamma_{\mu\nu}^2$. We first show that a single $D_\theta$ gate acting on an arc state obeys the same geometric rule as a $\mathrm{SWAP}$ gate, with the non-Gaussianity increment rescaled by $\sin^2(2\theta)$ (Sec.~\ref{sec:single_Dtheta}). For multiple doping gates, unraveling each $D_\theta$ into the Clifford gates $D_0$ and $D_{\pi/4}$ via a biased coin expresses $F$ as an average over stabilizer trajectories, up to interference terms that are suppressed on circuit average (Sec.~\ref{sec:many_Dtheta}). In the dilute scaling limit ($q\to 0$ at fixed $\theta$), this reduces the leading non-Gaussianity growth to the $\mathrm{SWAP}$-doped equation at the rescaled rate $\qeff=q\sin^2(2\theta)$ (Sec.~\ref{sec:partial_growth}), and extends the same statistical-mechanical description to the subsystem purity and trajectory-unraveled entropy (Sec.~\ref{sec:partial_renyi}).

\begin{figure*}[t]
    \centering
    \includegraphics{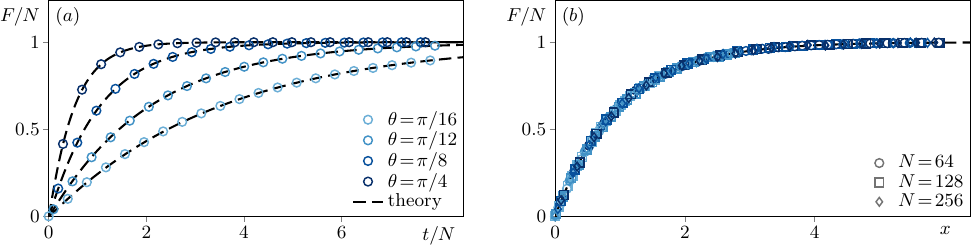}
    \caption{\textbf{Non-Gaussianity for $ZZ$-rotated $\mathrm{fSWAP}$ gates (periodic chain, $q=1/N$).} \textbf{(a)}~Stabilizer simulation of the unraveled dynamics at $N=1024$ ($800$ trajectories), compared with Eq.~\eqref{eq:rho_diff_partial} (black dashed lines). \textbf{(b)}~Monte Carlo sampling of the diagonal sum in Eq.~\eqref{eq:Gamma_squared} at $N=64$ ($400$ circuits), $N=128$ ($120$ circuits), and $N=256$ ($24$ circuits, omitting $\theta=\pi/16$), using the colors of (a), plotted against the rescaled time $x=2\qeff\sum_{\tau=1}^t P_{\rm q}(\tau)\simeq 2\qeff(t-\frac{3}{\sqrt{\pi}}\sqrt{t})$ and compared with $1-e^{-x}$ (black dashed line). Statistical errors are smaller than the markers, and no parameter is adjusted.}
    \label{fig:partial}
\end{figure*}

\subsection{Single \texorpdfstring{$D_\theta$}{D\_theta} gate}
\label{sec:single_Dtheta}

Let $\mathcal{B}$ be the four-Majorana block on which $D_\theta$ acts. Since $\mathrm{fSWAP}$ is Gaussian, only the factor $e^{-\im\theta P}$ can change $F$. Its action on a covariance matrix element $\Gamma_{\mu\nu}=-\im\langle\gamma_\mu\gamma_\nu\rangle$ depends on how many of the two modes $\mu,\nu$ lie in $\mathcal{B}$. If neither or both do, $\gamma_\mu\gamma_\nu$ commutes with $P$ and $\Gamma_{\mu\nu}$ is unchanged. If exactly one does, $\gamma_\mu\gamma_\nu$ anticommutes with $P$, so $e^{\im\theta P}\gamma_\mu\gamma_\nu\,e^{-\im\theta P}=\gamma_\mu\gamma_\nu\,e^{-2\im\theta P}$. Using $P^2=1$ yields
\begin{equation}
    \Gamma'_{\mu\nu}=\cos(2\theta)\,\Gamma_{\mu\nu}+\sin(2\theta)\,W_{\mu\nu} \, ,
    \label{eq:Gamma_update}
\end{equation}
with $W_{\mu\nu}=-\langle\gamma_\mu\gamma_\nu P\rangle$. 
A correlation $\Gamma_{\mu\nu}$ linking a mode in $\mathcal{B}$ to one outside it is therefore rescaled by $\cos(2\theta)$ and mixed with $W_{\mu\nu}$. Since the mode inside $\mathcal{B}$ appears once in $\gamma_\mu\gamma_\nu$ and once in $P$, it drops out of the product, so $W_{\mu\nu}$ is simply the expectation value of the outside mode multiplied by the remaining three Majoranas of $\mathcal{B}$.

Suppose first that only Clifford matchgates have acted on $|0\rangle^{\otimes N}$ prior to $D_\theta$, so the state is a Gaussian stabilizer (arc) state. In such a state, a Majorana string has expectation value $\pm 1$ if it is proportional to a stabilizer and $0$ otherwise. Hence $\Gamma_{\mu\nu}=\pm 1$ on arcs and $0$ otherwise, whereas $W_{\mu\nu}=\pm 1$ only if the four-mode string $\gamma_\mu\gamma_\nu P$ is a stabilizer. Because $P$ anticommutes with $\gamma_\mu\gamma_\nu$, the operators $-\im\gamma_\mu\gamma_\nu$ and $\gamma_\mu\gamma_\nu P$ anticommute and cannot both stabilize the state, so $\Gamma_{\mu\nu}$ and $W_{\mu\nu}$ cannot be simultaneously nonzero. Squaring Eq.~\eqref{eq:Gamma_update} then gives $(\Gamma'_{\mu\nu})^2=\cos^2(2\theta)\,\Gamma_{\mu\nu}^2+\sin^2(2\theta)\,W_{\mu\nu}^2$: each outgoing arc loses a fraction $\sin^2(2\theta)$ of its weight, which can be compensated only by nonzero $W_{\mu\nu}$.

Consider now a quartet block, whose four modes $1,\dots,4$ are paired by four distinct arcs to outside modes $\nu_1,\dots,\nu_4$. For $\mu=1$, the four-mode string $\gamma_1\gamma_\nu P\propto\gamma_\nu\gamma_2\gamma_3\gamma_4$ cannot be a stabilizer, because every stabilizer must contain both or neither endpoint of each arc and would therefore also need $\nu_2,\nu_3,\nu_4$. Hence all $W_{\mu\nu}$ vanish, the four arcs update as $\Gamma_{\mu\nu}^2\to\cos^2(2\theta)\,\Gamma_{\mu\nu}^2$, and $F$ increases by $4\sin^2(2\theta)$.

If instead the block contains a complete internal arc, say $(1,2)$, with modes $3$ and $4$ paired to outside modes $\nu_3$ and $\nu_4$, then $\gamma_3\gamma_{\nu_4}P\propto(\gamma_1\gamma_2)(\gamma_4\gamma_{\nu_4})$ is a product of two arcs and hence a stabilizer, and similarly for $\gamma_4\gamma_{\nu_3}P$. The reduction in $\Gamma_{3\nu_3}^2$ and $\Gamma_{4\nu_4}^2$ is therefore compensated by the growth of $\Gamma_{3\nu_4}^2$ and $\Gamma_{4\nu_3}^2$. In this case, $D_\theta$ acts as a Gaussian rotation between the two outgoing arcs and does not change $F$. Finally, if $\mathcal{B}$ contains two complete arcs, $P$ is itself a stabilizer up to a sign and $e^{-\im\theta P}$ merely adds a global phase. Altogether,
\begin{equation}
    \Delta F=\begin{cases}
    4\sin^2(2\theta) & \text{if $\mathcal{B}$ is a quartet block},\\
    0 & \text{otherwise},
    \end{cases}
    \label{eq:dopant_rule}
\end{equation}
so the geometric quartet condition is identical to $\mathrm{SWAP}$ doping, while $\theta$ rescales the generated non-Gaussianity by $\sin^2(2\theta)$ [Fig.~\ref{fig:schematic}(c)].
\subsection{Many \texorpdfstring{$D_\theta$}{D\_theta} gates and Clifford unraveling}
\label{sec:many_Dtheta}

After the first doping gate, the state is in general no longer a stabilizer state and Eq.~\eqref{eq:dopant_rule} cannot simply be iterated. To treat circuits with multiple $D_\theta$ gates, we therefore propagate each Hermitian bilinear $O_{\mu\nu}=-\im\gamma_\mu\gamma_\nu$ backward in the Heisenberg picture. A Clifford matchgate maps any Hermitian Majorana string $S$ to a single Hermitian string, and $D_\theta^\dagger S D_\theta=e^{\im\theta P}\tilde S\,e^{-\im\theta P}$ (with $\tilde S=\mathrm{fSWAP}^\dagger S\,\mathrm{fSWAP}$) likewise produces $\tilde S$ whenever $S$ has an even number of modes in $\mathcal{B}$. Whenever this overlap is odd, $\tilde S$ anticommutes with $P$ and branches into
\begin{equation}
    S\;\mapsto\;\cos(2\theta)\,\tilde S+\sin(2\theta)\,(-\im\tilde S P) \, ,
    \label{eq:heisenberg_branch}
\end{equation}
so the string either remains $\tilde S$ or is multiplied by $P$. Repeating this step backward down to $t=0$ expresses $O_{\mu\nu}(t)=\sum_h\alpha_h R_h$ as a sum over histories $h$, with real weights $\alpha_h$ given by products of $\cos(2\theta)$ and $\pm\sin(2\theta)$.
In the initial state $|0\rangle^{\otimes N}$, each final string obeys $\langle R_h\rangle=\pm 1$ if it is a product of site parities $Z_j=-\im\gamma_{2j-1}\gamma_{2j}$ and $0$ otherwise. Squaring $\Gamma_{\mu\nu}(t)=\sum_h\alpha_h\langle R_h\rangle$ separates diagonal and off-diagonal contributions,
\begin{equation}
    \Gamma_{\mu\nu}^2(t)=\sum_h\alpha_h^2\,\langle R_h\rangle^2+\sum_{h\neq h'}\alpha_h\alpha_{h'}\langle R_h\rangle\langle R_{h'}\rangle \, .
    \label{eq:Gamma_squared}
\end{equation}

\begin{figure*}[t]
    \centering
    \includegraphics{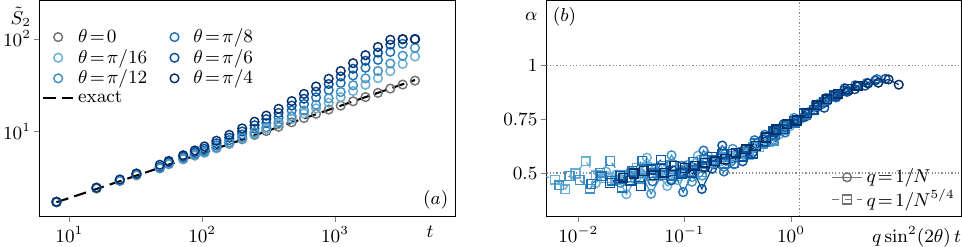}
    \caption{\textbf{Trajectory-unraveled entropy for $ZZ$-rotated $\mathrm{fSWAP}$ gates (open chain, half-chain cut, $N=200$).} \textbf{(a)}~Circuit average $\E[\St]$ at $q=1/N$ for $0\le\theta\le\pi/4$, evaluated from Eq.~\eqref{eq:purity_identity} ($300$ circuits with $32$ coin strings each, and $1500$ circuits at $\theta=0,\pi/4$), compared with the undoped arc entropy $G(t)$ (black dashed line). \textbf{(b)}~Local exponent $\alpha=d\ln\E[\St]/d\ln t$ versus $\qeff t=q\sin^2(2\theta)\,t$, using the colors of (a), for $q=1/N$ (circles) and $q=1/N^{5/4}$ (squares), up to $\E[\St]=80$. Dotted lines mark $\alpha=1/2$, $\alpha=1$, and the crossover reference $\qeff t\simeq 1.2$. Statistical errors in (a) are smaller than the markers.}
    \label{fig:renyi}
\end{figure*}

The diagonal sum has a direct classical unraveling [Fig.~\ref{fig:schematic}(c)]. Its weights $\alpha_h^2$ form a probability distribution: at each odd-overlap branching, the string stays $\tilde S$ with probability $\cos^2(2\theta)$ and is multiplied by $P$ with probability $\sin^2(2\theta)$, which matches the exact Heisenberg actions of the Clifford gates $D_0=\mathrm{fSWAP}$ and $D_{\pi/4}$, respectively. Replacing each $D_\theta$ gate independently by $D_{\pi/4}$ with probability $\sin^2(2\theta)$ or by $D_0$ with probability $\cos^2(2\theta)$ defines a coin string $\mathbf c$, whose single backward history $h(\mathbf c)$ occurs with exact probability $\alpha_h^2=\sin^{2|h|}(2\theta)\cos^{2(n_h-|h|)}(2\theta)$ (where $n_h$ counts the branchings of $h$ and $|h|$ counts those selecting $-\im\tilde S P$). Averaging over coin strings therefore reproduces the diagonal sum of Eq.~\eqref{eq:Gamma_squared} identically for every pair $(\mu,\nu)$, giving
\begin{equation}
    F(t)=\E_{\mathbf c}\big[F(\mathbf c)\big]-K(t) \, ,
    \label{eq:unravelling}
\end{equation}
where $F(\mathbf c)$ is the non-Gaussianity of the stabilizer state reached along the coin trajectory $\mathbf c$ and $K(t)$ collects all off-diagonal interference terms from Eq.~\eqref{eq:Gamma_squared}. 
In other words, each coin string defines a $\mathrm{SWAP}$-doped Clifford matchgate circuit of the type studied in Sec.~\ref{sec:swap}. Here, the $D_{\pi/4}$ gates act as $\mathrm{SWAP}$ gates up to single-qubit matchgates and appear at the rescaled rate $\qeff=q\sin^2(2\theta)$, whereas the $D_0$ gates are Gaussian matchgates and do not change $F$.

The interference term $K(t)$ is zero at $\theta=\pi/4$ and whenever the circuit contains at most one doping gate. For a given circuit with two or more doping gates, $K(t)$ is generally nonzero. As a simple example, two consecutive $D_\theta$ gates on the same quartet block combine into $e^{-2\im\theta P}$, giving $F=4\sin^2(4\theta)$ whereas the coin average gives $2\sin^2(4\theta)$. Once we average over the random matchgates, sign cancellations strongly reduce $\E[K(t)]$. Specifically, for a fixed permutation $\sigma_g$ of a matchgate $g$ on block $\mathcal B_g$, the four signs $\epsilon_g(\mu)=\pm 1$ are drawn uniformly under the single constraint $\prod_{\mu\in\mathcal B_g}\epsilon_g(\mu)=\operatorname{sgn}\sigma_g$. Let $D$ be the set of Majoranas where two histories $h\neq h'$ differ at gate $g$. The product $\langle R_h\rangle\langle R_{h'}\rangle$ then picks up the factor $\prod_{\mu\in D\cap\mathcal B_g}\epsilon_g(\mu)$. If $D\cap\mathcal B_g$ contains $1$, $2$, or $3$ modes, this sign is $\pm 1$ with equal probability and averages to zero. A pair of histories differing on $\mathcal B_g$ survives the average only when $D$ contains all four modes of $\mathcal B_g$, so that the two strings differ by the block parity $P_g$. Since this condition must hold at every matchgate between the doping events, only correlated clusters of doping gates contribute on average, namely at least two nearby doping gates at an open boundary or three in the bulk. For each Majorana mode, the number of such correlated configurations up to time $t$ scales at most as $O(t q^2 + t^2 q^3)$. On the dynamical timescale $qt=O(1)$, the circuit-averaged interference density therefore remains suppressed as $|\E[K(t)]|/N=O(q)$, and drops out at leading order in the dilute limit.

\subsection{Growth law}
\label{sec:partial_growth}

Neglecting the suppressed interference term $\E[K(t)]$ in Eq.~\eqref{eq:unravelling}, the circuit-averaged non-Gaussianity density $\rho_t=\E[F(t)]/N$ is governed by the stabilizer trajectories $\mathbf c$. Since each trajectory is a $\mathrm{SWAP}$-doped Clifford matchgate circuit with effective doping rate
\begin{equation}
    \qeff=q\sin^2(2\theta)
    \label{eq:qeff}
\end{equation}
(and additional Gaussian $\mathrm{fSWAP}$ gates at rate $q\cos^2(2\theta)$, which leave the diffusive arc dynamics unchanged in the dilute limit $q\to 0$), the difference equation of Sec.~\ref{sec:growth} [Eq.~\eqref{eq:rho_diff_eq}] carries over directly upon replacing $q\to\qeff$:
\begin{equation}
    \delta\rho_t = 2\qeff(1-\rho_t)\left[1-\frac{3}{4\sqrt{\pi t}}(2-\rho_t)\right] \, .
    \label{eq:rho_diff_partial}
\end{equation}
In the dilute scaling limit ($q\to 0$ at fixed $\theta$), non-Gaussianity therefore becomes extensive on the rescaled timescale
\begin{equation}
    t_{\rm NG}(\theta)\sim\frac{1}{\qeff}=\frac{1}{q\sin^2(2\theta)} \, ,
    \label{eq:tNG_partial}
\end{equation}
and approaches the universal exponential profile $\rho_t\simeq 1-e^{-2\qeff t}$ as $\qeff\to 0$ at fixed $\qeff t$. At finite system sizes, plotting the data against the shifted rescaled time $x=2\qeff\sum_{\tau=1}^t P_{\rm q}(\tau)=2\qeff t+O(\sqrt{\qeff})$ (where $P_{\rm q}(\tau)\simeq 1-3/(2\sqrt{\pi\tau})$ is the undoped quartet-block probability, differing from Eq.~\eqref{eq:rho_diff_partial} only at subleading order $O(\sqrt{\qeff})$) absorbs the early-time diffusive delay and collapses the finite-$N$ curves onto $1-e^{-x}$.

Figure~\ref{fig:partial} confirms this parameter-free scaling for periodic chains at $q=1/N$. Panel~(a) shows that stabilizer simulations of the unraveled dynamics at $N=1024$ match Eq.~\eqref{eq:rho_diff_partial} across all angles $\theta$, while panel~(b) demonstrates that direct Monte Carlo sampling of the diagonal sum in Eq.~\eqref{eq:Gamma_squared} across $N=64, 128, 256$ and all angles collapses cleanly onto $1-e^{-x}$.

\subsection{R\'enyi-2 entropy}
\label{sec:partial_renyi}

Because the subsystem purity $P_A=2^{-a}\sum_{Q\subseteq A}\langle Q\rangle^2$ of a contiguous segment $A$ of $a$ qubits is also linear in squared Majorana expectation values, the exact same backward Heisenberg unraveling splits the purity into a trajectory average and an interference term,
\begin{equation}
\begin{aligned}
    P_A&=\tilde P_A+I_A,\\
    \tilde P_A&=\E_{\mathbf c}\big[2^{-S_A(\mathbf c)}\big]=\E_{\mathbf c}\big[2^{-\frac{1}{2}n_{\rm cross}(\mathbf c)-\Delta S_A(\mathbf c)}\big] \, .
\end{aligned}
    \label{eq:purity_identity}
\end{equation}
Here we define the \emph{trajectory-unraveled entropy} $\St=-\log_2\tilde P_A$. By Jensen's inequality, $\St\le\E_{\mathbf c}[S_A(\mathbf c)]$, so $\St$ satisfies the trajectory-averaged non-Gaussian ceiling of Eq.~\eqref{eq:sandwich}. As for $K(t)$ in Eq.~\eqref{eq:unravelling}, the interference term $I_A$ vanishes identically for a single doping gate and is strongly suppressed on circuit average by random matchgate signs.

Because each trajectory $\mathbf c$ follows the $\mathrm{SWAP}$-doped dynamics at effective rate $\qeff$, the half-chain entropy $\St(t)$ exhibits a diffusive-to-ballistic crossover governed by $\qeff$. At early times ($t\ll 1/\qeff$), where $\rho_\tau\simeq 2\qeff\tau$ and $v_E(\qeff)\simeq b\sqrt{\qeff}$ [Eq.~\eqref{eq:vE}], the ballistic blob-fusion front of Eq.~\eqref{eq:front} grows as $S_{\rm fr}(t)\sim\sqrt{\qeff}\,(\qeff t^2)=(\qeff t)^{3/2}\sqrt{t}$. Balancing this front against the diffusive arc entropy $G(t)\sim\sqrt{t}$ cancels $\sqrt{t}$ and fixes the crossover timescale
\begin{equation}
    t_\times\sim\frac{1}{\qeff}=\frac{1}{q\sin^2(2\theta)} \, ,
    \label{eq:tx_renyi}
\end{equation}
extending the diffusive window by a factor $1/\sin^2(2\theta)$ at fixed $q$.

Figure~\ref{fig:renyi} confirms this scaling for $\E[\St]$ on an open chain of $N=200$ qubits. All curves follow the undoped arc entropy $G(t)$ at early times before crossing over to linear growth [Fig.~\ref{fig:renyi}(a)]. At late times, the curves with $0<\theta<\pi/4$ that reach saturation within the simulated window ($\theta=\pi/8,\pi/6$) plateau at the fixed-parity mean-purity value $N/2-1$ (as $\St$ averages $2^{-S_A(\mathbf c)}$ over trajectories before taking the logarithm), whereas at $\theta=\pi/4$ there is a single trajectory and $\St=S_A$ saturates at $\Sinf\simeq N/2-0.85$. Plotting the local exponent $\alpha=d\ln\E[\St]/d\ln t$ against $\qeff t=q\sin^2(2\theta)\,t$ collapses the data across all angles $\theta$ and both doping rates $q=1/N$ and $q=1/N^{5/4}$, showing a clear crossover from diffusive ($\alpha=1/2$) to ballistic ($\alpha=1$) growth around $\qeff t\sim 1$ [Fig.~\ref{fig:renyi}(b)].

Finally, transferring this crossover rigorously from $\St$ to the physical R\'enyi-2 entropy $S_2=\St-\log_2(1+I_A/\tilde P_A)$ remains an open problem, because sign cancellation in $\E[I_A]$ does not by itself bound the ratio $I_A/\tilde P_A$ once $\tilde P_A$ becomes exponentially small.

\section{Discussion and conclusions}
\label{sec:discussion}

We have shown that doped Clifford matchgate circuits provide an analytically tractable setting in which entanglement, participation entropy, and fermionic non-Gaussianity can all be tracked within one statistical-mechanical framework. Based on the diffusing Majorana arcs of the undoped circuit and their conversion into colored Majorana blobs by non-Gaussian gates, this description reveals a clear separation of timescales in the dilute scaling limit ($q=\eta/N^\beta$, $0\le\beta<2$). Non-Gaussianity becomes extensive first on $t_{\rm NG}\sim 1/q$ according to a parameter-free growth law. Breaking the undoped loop constraints to restore the fixed-parity Haar mean inverse participation ratio requires parametrically longer times $\gtrsim q^{-1}\ln N$, by which time nearly all initial arcs have encountered a doping gate. Entanglement is strictly bounded above by the non-Gaussian ceiling $\Delta S_A\le F/2$ and builds up a volume law via blob fusion at velocity $v_E\propto\sqrt q$, saturating at $t_{\rm sat}\sim N/\sqrt{q}$, parametrically later than both $t_{\rm NG}$ and the $q^{-1}\ln N$ saturation scale of non-Gaussianity. Moving off the stabilizer manifold via non-Clifford $ZZ$-rotated $\mathrm{fSWAP}$ gates $D_\theta$, a Clifford unraveling shows that $\qeff=q\sin^2(2\theta)$ controls the leading mean FAF in the dilute scaling limit and sets a crossover at $\qeff t=O(1)$ for the trajectory-unraveled entropy $\St$, up to purity interference terms.

Several open questions naturally arise. Deriving the prefactor of the blob-fusion velocity $v_E(q)$ microscopically, establishing a matching upper bound to Eq.~\eqref{eq:tP_bound} for Fock-space anticoncentration, and controlling purity interference $I_A/\tilde P_A$ alongside the von Neumann entropy and nonstabilizerness generated by $D_\theta$ for $0<\theta<\pi/4$ all remain intriguing theoretical challenges. Beyond unitary evolution, local fermion-parity measurements project unpaired modes back onto Gaussian arcs, rendering the colored Majorana picture a promising platform for measurement-induced transitions~\cite{Li2018,Skinner2019,Fisher2023,Li2019,Chan2019,Choi2020,GullansHuse2020PRX,Jian2020,Bao2020,Cao2019,Alberton2021,Turkeshi2021,Buchhold2021,Coppola2022,Fava2023,Poboiko2023,Paviglianiti2023,Poboiko2025,Liu2024noisy,Tirrito2025monitored,Sierant2026encoding,Magni2026purification} in fermionic magic resources. Equally compelling is the complementary limit of purely Gaussian non-Clifford doping, such as supplementing Clifford matchgates with single-qubit $T$ gates so that the state stays Gaussian while acquiring magic~\cite{Collura2024,Iannotti2026FNL,Collura2026nonlocal}. 

\begin{acknowledgments}
We thank M. Collura, J. De Nardis, L. Lumia, P. Sierant, A. Silva and P. S. Tarabunga for collaborations on related topics and discussions.
X.T. acknowledges support from DFG Emmy Noether Programme proposal ``Digital Quantum Matter Out-of-Equilibrium'' No.~560726973, DFG under Germany's Excellence Strategy -- Cluster of Excellence Matter and Light for Quantum Computing (ML4Q) EXC~2004/2 -- 390534769, and DFG Collaborative Research Center (CRC)~183 Project No.~277101999 -- project B01. E.T. was funded by the Swiss National Science Foundation
(SNSF) under Grant No. TMPFP2\_234754. E.T. acknowledges CINECA (Consorzio Interuniversitario per il Calcolo Automatico) award, under the ISCRA initiative and Leonardo early access program, for the availability of high-performance computing resources and support.

{\bf AI Statement.} Claude Opus 5.5 and Fable 5.2 (Anthropic) have been used to check the derivations, optimize and document the code, and improve the writing and presentation. Google Neon 4 (Google Antigravity) and Chatgpt Astra 6.3 (OpenAI) have been used to perform a pre-review of the manuscript. Any AI-generated content has been checked and vetted by the authors, who take full responsibility for it.
\end{acknowledgments}

\section*{Data and code availability}
The simulation code, numerical implementation details (documented in the repository README), and data supporting our results will be publicly shared upon publication.

\bibliography{ref}

@misc{lami2026fermionicporterthomasstatisticsemergence,
      title={{Fermionic Porter-Thomas statistics and their emergence in random matchgate circuits}}, 
      author={Guglielmo Lami},
      year={2026},
      eprint={2611.05479},
      archivePrefix={arXiv},
      primaryClass={quant-ph},
      url={https://arxiv.org/abs/2611.05479}, 
}

@article{Fisher2023,
  author  = {Fisher, Matthew P. A. and Khemani, Vedika and Nahum, Adam and Vijay, Sagar},
  title   = {Random Quantum Circuits},
  journal = {Annu. Rev. Condens. Matter Phys.},
  volume  = {14},
  pages   = {335--379},
  year    = {2023},
  doi     = {10.1146/annurev-conmatphys-031720-030658}
}

@incollection{Potter2022,
  author    = {Potter, Andrew C. and Vasseur, Romain},
  title     = {Entanglement Dynamics in Hybrid Quantum Circuits},
  booktitle = {Entanglement in Spin Chains: From Theory to Quantum Technology Applications},
  publisher = {Springer International Publishing},
  pages     = {211--249},
  year      = {2022},
  doi       = {10.1007/978-3-031-03998-0_9}
}

@incollection{Lunt2022,
  author    = {Lunt, Oliver and Richter, Jonas and Pal, Arijeet},
  title     = {Quantum Simulation Using Noisy Unitary Circuits and Measurements},
  booktitle = {Entanglement in Spin Chains: From Theory to Quantum Technology Applications},
  publisher = {Springer International Publishing},
  pages     = {251--284},
  year      = {2022},
  doi       = {10.1007/978-3-031-03998-0_10}
}

@article{Li2018,
  author  = {Li, Yaodong and Chen, Xiao and Fisher, Matthew P. A.},
  title   = {Quantum {Zeno} effect and the many-body entanglement transition},
  journal = {Phys. Rev. B},
  volume  = {98},
  pages   = {205136},
  year    = {2018},
  doi     = {10.1103/PhysRevB.98.205136}
}

@article{Skinner2019,
  author  = {Skinner, Brian and Ruhman, Jonathan and Nahum, Adam},
  title   = {Measurement-Induced Phase Transitions in the Dynamics of Entanglement},
  journal = {Phys. Rev. X},
  volume  = {9},
  pages   = {031009},
  year    = {2019},
  doi     = {10.1103/PhysRevX.9.031009}
}

@article{Chan2019,
  author  = {Chan, Amos and Nandkishore, Rahul M. and Pretko, Michael and Smith, Graeme},
  title   = {Unitary-projective entanglement dynamics},
  journal = {Phys. Rev. B},
  volume  = {99},
  pages   = {224307},
  year    = {2019},
  doi     = {10.1103/PhysRevB.99.224307}
}

@article{Cao2019,
  author  = {Cao, Xiangyu and Tilloy, Antoine and De Luca, Andrea},
  title   = {Entanglement in a fermion chain under continuous monitoring},
  journal = {SciPost Phys.},
  volume  = {7},
  pages   = {024},
  year    = {2019},
  doi     = {10.21468/SciPostPhys.7.2.024}
}

@article{Alberton2021,
  author  = {Alberton, Ori and Buchhold, Michael and Diehl, Sebastian},
  title   = {Entanglement Transition in a Monitored Free-Fermion Chain: From Extended Criticality to Area Law},
  journal = {Phys. Rev. Lett.},
  volume  = {126},
  pages   = {170602},
  year    = {2021},
  doi     = {10.1103/PhysRevLett.126.170602}
}

@article{Turkeshi2021,
  author  = {Turkeshi, Xhek and Biella, Alberto and Fazio, Rosario and Dalmonte, Marcello and Schir{\`o}, Marco},
  title   = {Measurement-induced entanglement transitions in the quantum {Ising} chain: From infinite to zero clicks},
  journal = {Phys. Rev. B},
  volume  = {103},
  pages   = {224210},
  year    = {2021},
  doi     = {10.1103/PhysRevB.103.224210}
}

@article{Poboiko2023,
  author  = {Poboiko, Igor and P{\"o}pperl, Paul and Gornyi, Igor V. and Mirlin, Alexander D.},
  title   = {Theory of Free Fermions under Random Projective Measurements},
  journal = {Phys. Rev. X},
  volume  = {13},
  pages   = {041046},
  year    = {2023},
  doi     = {10.1103/PhysRevX.13.041046}
}

@article{Valiant2002,
  author  = {Valiant, Leslie G.},
  title   = {Quantum Circuits That Can Be Simulated Classically in Polynomial Time},
  journal = {SIAM J. Comput.},
  volume  = {31},
  number  = {4},
  pages   = {1229--1254},
  year    = {2002},
  doi     = {10.1137/S0097539700377025}
}

@article{Terhal2002,
  author  = {Terhal, Barbara M. and DiVincenzo, David P.},
  title   = {Classical simulation of noninteracting-fermion quantum circuits},
  journal = {Phys. Rev. A},
  volume  = {65},
  pages   = {032325},
  year    = {2002},
  doi     = {10.1103/PhysRevA.65.032325}
}

@article{Jozsa2008,
  author  = {Jozsa, Richard and Miyake, Akimasa},
  title   = {Matchgates and classical simulation of quantum circuits},
  journal = {Proc. R. Soc. A},
  volume  = {464},
  pages   = {3089--3106},
  year    = {2008},
  doi     = {10.1098/rspa.2008.0189}
}

@article{Hebenstreit2019,
  author  = {Hebenstreit, Martin and Jozsa, Richard and Kraus, Barbara and Strelchuk, Sergii and Yoganathan, Mithuna},
  title   = {All Pure Fermionic Non-{Gaussian} States Are Magic States for Matchgate Computations},
  journal = {Phys. Rev. Lett.},
  volume  = {123},
  pages   = {080503},
  year    = {2019},
  doi     = {10.1103/PhysRevLett.123.080503}
}

@article{Dias2024,
  author  = {Dias, Beatriz and Koenig, Robert},
  title   = {Classical simulation of non-{Gaussian} fermionic circuits},
  journal = {Quantum},
  volume  = {8},
  pages   = {1350},
  year    = {2024},
  doi     = {10.22331/q-2024-05-21-1350}
}

@article{ReardonSmith2024,
  author  = {Reardon-Smith, Oliver and Oszmaniec, Micha{\l} and Korzekwa, Kamil},
  title   = {Improved simulation of quantum circuits dominated by free fermionic operations},
  journal = {Quantum},
  volume  = {8},
  pages   = {1549},
  year    = {2024},
  doi     = {10.22331/q-2024-12-04-1549}
}

@article{Mele2025,
  author  = {Mele, Antonio Anna and Herasymenko, Yaroslav},
  title   = {Efficient Learning of Quantum States Prepared with Few Fermionic Non-{Gaussian} Gates},
  journal = {PRX Quantum},
  volume  = {6},
  pages   = {010319},
  year    = {2025},
  doi     = {10.1103/PRXQuantum.6.010319}
}

@article{Sierant2025,
  author  = {Sierant, Piotr and Stornati, Paolo and Turkeshi, Xhek},
  title   = {Fermionic Magic Resources of Quantum Many-Body Systems},
  journal = {PRX Quantum},
  volume  = {7},
  pages   = {010302},
  year    = {2026},
  eprint  = {2506.00116},
  archivePrefix = {arXiv},
  doi     = {10.1103/3yx4-1j27}
}

@article{Paviglianiti2025,
  author  = {Paviglianiti, Alessio and Lumia, Luca and Tirrito, Emanuele and Silva, Alessandro and Collura, Mario and Turkeshi, Xhek and Lami, Guglielmo},
  title   = {Emergence of Generic Entanglement Structure in Doped Matchgate Circuits},
  journal = {Phys. Rev. Lett.},
  volume  = {136},
  pages   = {020403},
  year    = {2026},
  eprint  = {2507.12526},
  archivePrefix = {arXiv},
  doi     = {10.1103/w97w-7zny}
}

@article{Zhou2020,
  author  = {Zhou, Shiyu and Yang, Zhi-Cheng and Hamma, Alioscia and Chamon, Claudio},
  title   = {Single {T} gate in a {Clifford} circuit drives transition to universal entanglement spectrum statistics},
  journal = {SciPost Phys.},
  volume  = {9},
  pages   = {087},
  year    = {2020},
  doi     = {10.21468/SciPostPhys.9.6.087}
}

@article{Leone2021,
  author  = {Leone, Lorenzo and Oliviero, Salvatore F. E. and Zhou, You and Hamma, Alioscia},
  title   = {Quantum Chaos is Quantum},
  journal = {Quantum},
  volume  = {5},
  pages   = {453},
  year    = {2021},
  doi     = {10.22331/q-2021-05-04-453}
}

@article{Bejan2024,
  author  = {Bejan, Mircea and McLauchlan, Campbell and B{\'e}ri, Benjamin},
  title   = {Dynamical Magic Transitions in Monitored {Clifford+T} Circuits},
  journal = {PRX Quantum},
  volume  = {5},
  pages   = {030332},
  year    = {2024},
  doi     = {10.1103/PRXQuantum.5.030332}
}

@article{Tarabunga2024,
  author  = {Tarabunga, Poetri Sonya and Tirrito, Emanuele},
  title   = {Magic transition in measurement-only circuits},
  journal = {npj Quantum Inf.},
  volume  = {11},
  pages   = {166},
  year    = {2025},
  doi     = {10.1038/s41534-025-01104-y},
  eprint  = {2407.15939},
  archivePrefix = {arXiv},
  primaryClass  = {quant-ph}
}

@article{Magni2025,
  author  = {Magni, Beatrice and Turkeshi, Xhek},
  title   = {Quantum Complexity and Chaos in Many-Qudit Doped {Clifford} Circuits},
  journal = {Quantum},
  volume  = {9},
  pages   = {1956},
  year    = {2025},
  doi     = {10.22331/q-2025-12-24-1956},
  eprint  = {2506.02127},
  archivePrefix = {arXiv},
  primaryClass  = {quant-ph}
}

@article{MorralYepes2025,
  author  = {Morral-Yepes, Ra{\'u}l and Langer, Marc and Gammon-Smith, Adam and Kraus, Barbara and Pollmann, Frank},
  title   = {Disentangling strategies and entanglement transitions in unitary circuit games with matchgates},
  journal = {Quantum},
  volume  = {10},
  pages   = {2087},
  year    = {2026},
  doi     = {10.22331/q-2026-04-28-2087},
  eprint  = {2507.05055},
  archivePrefix = {arXiv},
  primaryClass  = {quant-ph}
}

@article{Nahum2013,
  author  = {Nahum, Adam and Serna, Pablo and Somoza, Andres M. and Ortu{\~n}o, Miguel},
  title   = {Loop models with crossings},
  journal = {Phys. Rev. B},
  volume  = {87},
  pages   = {184204},
  year    = {2013},
  doi     = {10.1103/PhysRevB.87.184204}
}

@article{Klocke2023,
  author  = {Klocke, Kai and Buchhold, Michael},
  title   = {Majorana Loop Models for Measurement-Only Quantum Circuits},
  journal = {Phys. Rev. X},
  volume  = {13},
  pages   = {041028},
  year    = {2023},
  doi     = {10.1103/PhysRevX.13.041028}
}

@article{Dahlsten2006,
  author  = {Dahlsten, Oscar C. O. and Plenio, Martin B.},
  title   = {Entanglement probability distribution of bi-partite randomised stabilizer states},
  journal = {Quantum Inf. Comput.},
  volume  = {6},
  pages   = {527--538},
  year    = {2006},
  doi     = {10.26421/QIC6.6-5},
  eprint  = {quant-ph/0511119},
  archivePrefix = {arXiv}
}

@article{Chitambar2019,
  author = {Chitambar, Eric and Gour, Gilad},
  title = {Quantum resource theories},
  journal = {Rev. Mod. Phys.}, volume = {91}, pages = {025001}, year = {2019},
  doi = {10.1103/RevModPhys.91.025001}}

@article{Horodecki2009,
  author = {Horodecki, Ryszard and Horodecki, Pawe{\l} and Horodecki, Micha{\l} and Horodecki, Karol},
  title = {Quantum entanglement},
  journal = {Rev. Mod. Phys.}, volume = {81}, pages = {865}, year = {2009},
  doi = {10.1103/RevModPhys.81.865}}

@article{Aaronson2004,
  author = {Aaronson, Scott and Gottesman, Daniel},
  title = {Improved simulation of stabilizer circuits},
  journal = {Phys. Rev. A}, volume = {70}, pages = {052328}, year = {2004},
  doi = {10.1103/PhysRevA.70.052328}}

@article{Bravyi2005,
  author = {Bravyi, Sergey and Kitaev, Alexei},
  title = {Universal quantum computation with ideal {Clifford} gates and noisy ancillas},
  journal = {Phys. Rev. A}, volume = {71}, pages = {022316}, year = {2005},
  doi = {10.1103/PhysRevA.71.022316}}

@article{Veitch2014,
  author = {Veitch, Victor and Hamed Mousavian, S. A. and Gottesman, Daniel and Emerson, Joseph},
  title = {The resource theory of stabilizer quantum computation},
  journal = {New J. Phys.}, volume = {16}, pages = {013009}, year = {2014},
  doi = {10.1088/1367-2630/16/1/013009}}

@article{Leone2022,
  author = {Leone, Lorenzo and Oliviero, Salvatore F. E. and Hamma, Alioscia},
  title = {Stabilizer {R}\'enyi entropy},
  journal = {Phys. Rev. Lett.}, volume = {128}, pages = {050402}, year = {2022},
  doi = {10.1103/PhysRevLett.128.050402}}

@article{Baumgratz2014,
  author = {Baumgratz, T. and Cramer, M. and Plenio, M. B.},
  title = {Quantifying coherence},
  journal = {Phys. Rev. Lett.}, volume = {113}, pages = {140401}, year = {2014},
  doi = {10.1103/PhysRevLett.113.140401}}

@article{Streltsov2017,
  author = {Streltsov, Alexander and Adesso, Gerardo and Plenio, Martin B.},
  title = {Colloquium: Quantum coherence as a resource},
  journal = {Rev. Mod. Phys.}, volume = {89}, pages = {041003}, year = {2017},
  doi = {10.1103/RevModPhys.89.041003}}

@article{Hangleiter2018,
  author = {Hangleiter, Dominik and Bermejo-Vega, Juan and Schwarz, Martin and Eisert, Jens},
  title = {Anticoncentration theorems for schemes showing a quantum speedup},
  journal = {Quantum}, volume = {2}, pages = {65}, year = {2018},
  doi = {10.22331/q-2018-05-22-65}}

@article{Dalzell2022,
  author = {Dalzell, Alexander M. and Hunter-Jones, Nicholas and Brand\~ao, Fernando G. S. L.},
  title = {Random quantum circuits anticoncentrate in log depth},
  journal = {PRX Quantum}, volume = {3}, pages = {010333}, year = {2022},
  doi = {10.1103/PRXQuantum.3.010333}}

@article{TurkeshiSierant2024,
  author = {Turkeshi, Xhek and Sierant, Piotr},
  title = {Hilbert space delocalization under random unitary circuits},
  journal = {Entropy}, volume = {26}, pages = {471}, year = {2024},
  doi = {10.3390/e26060471}}

@article{Turkeshi2025magic,
  author = {Turkeshi, Xhek and Tirrito, Emanuele and Sierant, Piotr},
  title = {Magic spreading in random quantum circuits},
  journal = {Nat. Commun.}, volume = {16}, pages = {2575}, year = {2025},
  doi = {10.1038/s41467-025-57704-x}}

@article{Bertini2025rpc,
  author = {Bertini, Bruno and Klobas, Katja and Kos, Pavel and Malz, Daniel},
  title = {Quantum and classical dynamics with random permutation circuits},
  journal = {Phys. Rev. X}, volume = {15}, pages = {011015}, year = {2025},
  doi = {10.1103/PhysRevX.15.011015}}

@article{Nahum2017,
  author = {Nahum, Adam and Ruhman, Jonathan and Vijay, Sagar and Haah, Jeongwan},
  title = {Quantum entanglement growth under random unitary dynamics},
  journal = {Phys. Rev. X}, volume = {7}, pages = {031016}, year = {2017},
  doi = {10.1103/PhysRevX.7.031016}}

@article{Calabrese2005,
  author = {Calabrese, Pasquale and Cardy, John},
  title = {Evolution of entanglement entropy in one-dimensional systems},
  journal = {J. Stat. Mech.}, volume = {2005}, pages = {P04010}, year = {2005},
  doi = {10.1088/1742-5468/2005/04/P04010}}

@article{Bertini2019PRX,
  author = {Bertini, Bruno and Kos, Pavel and Prosen, Toma\v{z}},
  title = {Entanglement spreading in a minimal model of maximal many-body quantum chaos},
  journal = {Phys. Rev. X}, volume = {9}, pages = {021033}, year = {2019},
  doi = {10.1103/PhysRevX.9.021033}}

@article{Bertini2019PRL,
  author = {Bertini, Bruno and Kos, Pavel and Prosen, Toma\v{z}},
  title = {Exact correlation functions for dual-unitary lattice models in 1+1 dimensions},
  journal = {Phys. Rev. Lett.}, volume = {123}, pages = {210601}, year = {2019},
  doi = {10.1103/PhysRevLett.123.210601}}

@article{Oszmaniec2022,
  author = {Oszmaniec, Micha{\l} and Dangniam, Ninnat and Morales, Mauro E. S. and Zimbor\'as, Zolt\'an},
  title = {Fermion sampling: A robust quantum computational advantage scheme using fermionic linear optics and magic input states},
  journal = {PRX Quantum}, volume = {3}, pages = {020328}, year = {2022},
  doi = {10.1103/PRXQuantum.3.020328}}

@article{Trigueros2026,
  title = {{Unitary Designs from Doped Matchgate Circuits}},
  author = {Ballar Trigueros, Fabian and Sun, Zheng-Hang and Turkeshi, Xhek and Sierant, Piotr and Tarabunga, Poetri Sonya},
  journal = {PRX Quantum},
  volume = {7},
  issue = {4},
  pages = {043040},
  numpages = {42},
  year = {2026},
  month = {Nov},
  publisher = {American Physical Society},
  doi = {10.1103/l772-8cvn},
  url = {https://link.aps.org/doi/10.1103/l772-8cvn}
}

@article{Claeys2025,
  author  = {Claeys, Pieter W. and De Tomasi, Giuseppe},
  title   = {Fock-Space Delocalization and the Emergence of the {Porter-Thomas} Distribution from Dual-Unitary Dynamics},
  journal = {Phys. Rev. Lett.},
  volume  = {134},
  pages   = {050405},
  year    = {2025},
  doi     = {10.1103/PhysRevLett.134.050405}
}

@article{Bejan2026,
  author  = {Bejan, Mircea and Claeys, Pieter W. and Yao, Jiangtian},
  title   = {Spreading of Magic Resource under Unitary {Clifford} Dynamics},
  journal = {Phys. Rev. Lett.},
  volume  = {137},
  pages   = {180402},
  year    = {2026},
  doi     = {10.1103/tzn2-h5nk}
}

@misc{tarabunga2026computable,
  author  = {Tarabunga, Poetri Sonya and Jobst, Bernhard and Morral-Yepes, Ra{\'u}l and Langer, Marc and Kraus, Barbara and Pollmann, Frank and Lin, Sheng-Hsuan},
  title   = {Computable fermionic non-{Gaussianity} from the covariance matrix},
  year    = {2026},
  eprint  = {2607.02242},
  archivePrefix = {arXiv},
  primaryClass  = {quant-ph}
}

@misc{paviglianiti2026strongtoweak,
      title={{Strong-to-Weak Spontaneous Symmetry Breaking in Monitored Clifford Matchgate Circuits}}, 
      author={Alessio Paviglianiti},
      year={2026},
      eprint={2612.17818},
      archivePrefix={arXiv},
      primaryClass={quant-ph},
      url={https://arxiv.org/abs/2612.17818}, 
}

@article{Paviglianiti2023,
  title = {{Multipartite entanglement in the measurement-induced phase transition of the quantum Ising chain}},
  author = {Paviglianiti, Alessio and Silva, Alessandro},
  journal = {Phys. Rev. B},
  volume = {108},
  issue = {18},
  pages = {184302},
  numpages = {7},
  year = {2023},
  month = {Nov},
  publisher = {American Physical Society},
  doi = {10.1103/PhysRevB.108.184302},
  url = {https://link.aps.org/doi/10.1103/PhysRevB.108.184302}
}

@article{Collura2024,
  author  = {Collura, Mario and De Nardis, Jacopo and Alba, Vincenzo and Lami, Guglielmo},
  title   = {The non-stabilizerness of fermionic {Gaussian} states},
  journal = {Quantum},
  volume  = {10},
  pages   = {2036},
  year    = {2026},
  doi     = {10.22331/q-2026-03-23-2036},
  eprint  = {2412.05367},
  archivePrefix = {arXiv},
  primaryClass  = {quant-ph}
}

@article{AaronsonArkhipov2011,
  author  = {Aaronson, Scott and Arkhipov, Alex},
  title   = {The computational complexity of linear optics},
  journal = {Theory Comput.},
  volume  = {9},
  pages   = {143--252},
  year    = {2013},
  doi     = {10.4086/toc.2013.v009a004}
}

@article{Bouland2019,
  author  = {Bouland, Adam and Fefferman, Bill and Nirkhe, Chinmay and Vazirani, Umesh},
  title   = {On the complexity and verification of quantum random circuit sampling},
  journal = {Nat. Phys.},
  volume  = {15},
  pages   = {159--163},
  year    = {2019},
  doi     = {10.1038/s41567-018-0318-2}
}

@article{Boixo2018,
  author  = {Boixo, Sergio and Isakov, Sergei V. and Smelyanskiy, Vadim N. and Babbush, Ryan and Ding, Nan and Jiang, Zhang and Bremner, Michael J. and Martinis, John M. and Neven, Hartmut},
  title   = {Characterizing quantum supremacy in near-term devices},
  journal = {Nat. Phys.},
  volume  = {14},
  pages   = {595--600},
  year    = {2018},
  doi     = {10.1038/s41567-018-0124-x}
}

@article{HangleiterEisert2023,
  author  = {Hangleiter, Dominik and Eisert, Jens},
  title   = {Computational advantage of quantum random sampling},
  journal = {Rev. Mod. Phys.},
  volume  = {95},
  pages   = {035001},
  year    = {2023},
  doi     = {10.1103/RevModPhys.95.035001}
}

@article{Gottesman1998,
  author  = {Gottesman, Daniel},
  title   = {Theory of fault-tolerant quantum computation},
  journal = {Phys. Rev. A},
  volume  = {57},
  pages   = {127--137},
  year    = {1998},
  doi     = {10.1103/PhysRevA.57.127}
}

@misc{Gottesman1999,
      title={{The Heisenberg Representation of Quantum Computers}}, 
      author={Daniel Gottesman},
      year={1998},
      eprint={quant-ph/9807006},
      archivePrefix={arXiv},
      url={https://arxiv.org/abs/quant-ph/9807006}, 
}

@article{Gross2006,
  author  = {Gross, David},
  title   = {Hudson's theorem for finite-dimensional quantum systems},
  journal = {J. Math. Phys.},
  volume  = {47},
  pages   = {122107},
  year    = {2006},
  doi     = {10.1063/1.2393152}
}

@article{Howard2017,
  author  = {Howard, Mark and Campbell, Earl},
  title   = {Application of a Resource Theory for Magic States to Fault-Tolerant Quantum Computing},
  journal = {Phys. Rev. Lett.},
  volume  = {118},
  pages   = {090501},
  year    = {2017},
  doi     = {10.1103/PhysRevLett.118.090501}
}

@article{BravyiGosset2016,
  author  = {Bravyi, Sergey and Gosset, David},
  title   = {Improved Classical Simulation of Quantum Circuits Dominated by {Clifford} Gates},
  journal = {Phys. Rev. Lett.},
  volume  = {116},
  pages   = {250501},
  year    = {2016},
  doi     = {10.1103/PhysRevLett.116.250501}
}

@article{Bravyi2019,
  author  = {Bravyi, Sergey and Browne, Dan and Calpin, Padraic and Campbell, Earl and Gosset, David and Howard, Mark},
  title   = {Simulation of quantum circuits by low-rank stabilizer decompositions},
  journal = {Quantum},
  volume  = {3},
  pages   = {181},
  year    = {2019},
  doi     = {10.22331/q-2019-09-02-181}
}

@article{LiuWinter2022,
  author  = {Liu, Zi-Wen and Winter, Andreas},
  title   = {Many-Body Quantum Magic},
  journal = {PRX Quantum},
  volume  = {3},
  pages   = {020333},
  year    = {2022},
  doi     = {10.1103/PRXQuantum.3.020333}
}

@article{JordanWigner1928,
  author  = {Jordan, Pascual and Wigner, Eugene},
  title   = {{\"U}ber das {Paulische} {Ä}quivalenzverbot},
  journal = {Z. Phys.},
  volume  = {47},
  pages   = {631--651},
  year    = {1928},
  doi     = {10.1007/BF01331938}
}

@misc{Knill2001,
  author        = {Knill, Emanuel},
  title         = {Fermionic linear optics and matchgates},
  year          = {2001},
  eprint        = {quant-ph/0108033},
  archivePrefix = {arXiv}
}

@article{Bravyi2005FLO,
author = {Bravyi, Sergey}, title = {Lagrangian representation for fermionic linear optics}, year = {2005}, issue_date = {May 2005}, publisher = {Rinton Press, Incorporated}, address = {Paramus, NJ}, volume = {5}, number = {3}, issn = {1533-7146},journal = {Quantum Info. Comput.}, month = may, pages = {216–238}, numpages = {23}}

@article{Jozsa2010,
  author  = {Jozsa, Richard and Kraus, Barbara and Miyake, Akimasa and Watrous, John},
  title   = {Matchgate and space-bounded quantum computations are equivalent},
  journal = {Proc. R. Soc. A},
  volume  = {466},
  pages   = {809--830},
  year    = {2010},
  doi     = {10.1098/rspa.2009.0433}
}

@article{Brod2016,
  author  = {Brod, Daniel J.},
  title   = {Efficient classical simulation of matchgate circuits with generalized inputs and measurements},
  journal = {Phys. Rev. A},
  volume  = {93},
  pages   = {062332},
  year    = {2016},
  doi     = {10.1103/PhysRevA.93.062332}
}

@article{Surace2022,
  author  = {Surace, Jacopo and Tagliacozzo, Luca},
  title   = {Fermionic {Gaussian} states: an introduction to numerical approaches},
  journal = {SciPost Phys. Lect. Notes},
  pages   = {54},
  year    = {2022},
  doi     = {10.21468/SciPostPhysLectNotes.54}
}

@misc{Mocherla2024,
  author        = {Mocherla, A. and Lao, L. and Browne, D. E.},
  title         = {Extending matchgate simulation methods to universal quantum circuits},
  year          = {2024},
  eprint        = {2302.02654},
  archivePrefix = {arXiv},
  primaryClass  = {quant-ph}
}

@article{Marian2013,
  author  = {Marian, Paulina and Marian, Tudor A.},
  title   = {Relative entropy is an exact measure of non-{Gaussianity}},
  journal = {Phys. Rev. A},
  volume  = {88},
  pages   = {012322},
  year    = {2013},
  doi     = {10.1103/PhysRevA.88.012322}
}

@article{LamiRegula2018,
  author  = {Lami, Ludovico and Regula, Bartosz and Wang, Xin and Nichols, Rosanna and Winter, Andreas and Adesso, Gerardo},
  title   = {Gaussian quantum resource theories},
  journal = {Phys. Rev. A},
  volume  = {98},
  pages   = {022335},
  year    = {2018},
  doi     = {10.1103/PhysRevA.98.022335}
}

@article{Gottlieb2005,
  author  = {Gottlieb, Alex D. and Mauser, Norbert J.},
  title   = {New Measure of Electron Correlation},
  journal = {Phys. Rev. Lett.},
  volume  = {95},
  pages   = {123003},
  year    = {2005},
  doi     = {10.1103/PhysRevLett.95.123003}
}

@article{Hakkaku2022,
  author  = {Hakkaku, Shigeo and Tashima, Yuichiro and Mitarai, Kosuke and Mizukami, Wataru and Fujii, Keisuke},
  title   = {Quantifying fermionic nonlinearity of quantum circuits},
  journal = {Phys. Rev. Res.},
  volume  = {4},
  pages   = {043100},
  year    = {2022},
  doi     = {10.1103/PhysRevResearch.4.043100}
}

@misc{Cudby2024,
      title={Gaussian decomposition of magic states for matchgate computations}, 
      author={Joshua Cudby and Sergii Strelchuk},
      year={2025},
      eprint={2307.12654},
      archivePrefix={arXiv},
      primaryClass={quant-ph},
      url={https://arxiv.org/abs/2307.12654}, 
}

@misc{ReardonSmith2024extent,
  author        = {Reardon-Smith, Oliver},
  title         = {The fermionic linear optical extent is multiplicative for 4 qubit parity eigenstates},
  year          = {2024},
  eprint        = {2407.20934},
  archivePrefix = {arXiv},
  primaryClass  = {quant-ph}
}

@article{Bittel2024fermion,
  title = {{Optimal Trace-Distance Bounds for Free-Fermionic States: Testing and Improved Tomography}},
  author = {Bittel, Lennart and Mele, Antonio Anna and Eisert, Jens and Leone, Lorenzo},
  journal = {PRX Quantum},
  volume = {6},
  issue = {3},
  pages = {030341},
  numpages = {44},
  year = {2025},
  month = {Sep},
  publisher = {American Physical Society},
  doi = {10.1103/pzx6-nkfb},
  url = {https://link.aps.org/doi/10.1103/pzx6-nkfb}
}

@misc{Lyu2024,
  author        = {Lyu, Xingjian and Bu, Kaifeng},
  title         = {Fermionic {Gaussian} testing and non-{Gaussian} measures via convolution},
  year          = {2024},
  eprint        = {2409.08180},
  archivePrefix = {arXiv},
  primaryClass  = {quant-ph}
}

@misc{Coffman2025,
  author        = {Coffman, Luke and Smith, Graeme and Gao, Xun},
  title         = {Measuring non-{Gaussian} magic in fermions: Convolution, entropy, and the violation of {Wick}'s theorem and the matchgate identity},
  year          = {2025},
  eprint        = {2501.06179},
  archivePrefix = {arXiv},
  primaryClass  = {quant-ph}
}

@article{Lumia2024,
  author  = {Lumia, Luca and Tirrito, Emanuele and Fazio, Rosario and Collura, Mario},
  title   = {Measurement-induced transitions beyond {Gaussianity}: A single particle description},
  journal = {Phys. Rev. Res.},
  volume  = {6},
  pages   = {023176},
  year    = {2024},
  doi     = {10.1103/PhysRevResearch.6.023176}
}

@misc{Wille2025,
  author        = {Wille, C. and Strelchuk, S.},
  title         = {Classical simulation of parity-preserving quantum circuits},
  year          = {2025},
  eprint        = {2504.19317},
  archivePrefix = {arXiv},
  primaryClass  = {quant-ph}
}

@misc{Miller2025,
      title={{Simulation of Fermionic circuits using Majorana Propagation}}, 
      author={Aaron Miller and Joachim Favre and Zoë Holmes and {\"O}zlem Salehi and Rahul Chakraborty and Anton Nykänen and Zoltán Zimborás and Adam Glos and Guillermo García-Pérez},
      year={2025},
      eprint={2503.18939},
      archivePrefix={arXiv},
      primaryClass={quant-ph},
      url={https://arxiv.org/abs/2503.18939}, 
}

@article{Wan2023,
  author  = {Wan, Kianna and Huggins, William J. and Lee, Joonho and Babbush, Ryan},
  title   = {Matchgate shadows for fermionic quantum simulation},
  journal = {Commun. Math. Phys.},
  volume  = {404},
  pages   = {629--700},
  year    = {2023},
  doi     = {10.1007/s00220-023-04844-0}
}

@article{Williamson1936,
  author  = {Williamson, John},
  title   = {On the algebraic problem concerning the normal forms of linear dynamical systems},
  journal = {Am. J. Math.},
  volume  = {58},
  pages   = {141--163},
  year    = {1936},
  doi     = {10.2307/2371062}
}

@article{Zumino1962,
  author  = {Zumino, Bruno},
  title   = {Normal forms of complex matrices},
  journal = {J. Math. Phys.},
  volume  = {3},
  pages   = {1055--1057},
  year    = {1962},
  doi     = {10.1063/1.1724294}
}

@article{Luitz2014,
  author  = {Luitz, David J. and Laflorencie, Nicolas and Alet, Fabien},
  title   = {Participation spectroscopy and entanglement {Hamiltonian} of quantum spin models},
  journal = {J. Stat. Mech.},
  volume  = {2014},
  pages   = {P08007},
  year    = {2014},
  doi     = {10.1088/1742-5468/2014/08/P08007}
}

@article{Mace2019,
  author  = {Mac{\'e}, Nicolas and Alet, Fabien and Laflorencie, Nicolas},
  title   = {Multifractal Scalings Across the Many-Body Localization Transition},
  journal = {Phys. Rev. Lett.},
  volume  = {123},
  pages   = {180601},
  year    = {2019},
  doi     = {10.1103/PhysRevLett.123.180601}
}

@article{Paviglianiti2025estimating,
  title = {{Estimating Nonstabilizerness Dynamics Without Simulating It}},
  author = {Paviglianiti, Alessio and Lami, Guglielmo and Collura, Mario and Silva, Alessandro},
  journal = {PRX Quantum},
  volume = {6},
  issue = {3},
  pages = {030320},
  numpages = {17},
  year = {2025},
  month = {Aug},
  publisher = {American Physical Society},
  doi = {10.1103/msm2-vmg7},
  url = {https://link.aps.org/doi/10.1103/msm2-vmg7}
}

@article{SierantTurkeshi2022PRL,
  author  = {Sierant, Piotr and Turkeshi, Xhek},
  title   = {Universal Behavior beyond Multifractality of Wave Functions at Measurement-Induced Phase Transitions},
  journal = {Phys. Rev. Lett.},
  volume  = {128},
  pages   = {130605},
  year    = {2022},
  doi     = {10.1103/PhysRevLett.128.130605}
}

@article{TurkeshiSchiroSierant2023,
  author  = {Turkeshi, Xhek and Schir{\`o}, Marco and Sierant, Piotr},
  title   = {Measuring nonstabilizerness via multifractal flatness},
  journal = {Phys. Rev. A},
  volume  = {108},
  pages   = {042408},
  year    = {2023},
  doi     = {10.1103/PhysRevA.108.042408}
}

@article{LamiDeNardisTurkeshi2025,
  author  = {Lami, Guglielmo and De Nardis, Jacopo and Turkeshi, Xhek},
  title   = {Anticoncentration and State Design of Random Tensor Networks},
  journal = {Phys. Rev. Lett.},
  volume  = {134},
  pages   = {010401},
  year    = {2025},
  doi     = {10.1103/PhysRevLett.134.010401}
}

@article{Sauliere2025,
  title = {Universality in the anticoncentration of chaotic quantum circuits},
  author = {Sauliere, Arman and Magni, Beatrice and Lami, Guglielmo and Turkeshi, Xhek and De Nardis, Jacopo},
  journal = {Phys. Rev. B},
  volume = {112},
  issue = {13},
  pages = {134312},
  numpages = {14},
  year = {2025},
  month = {Oct},
  publisher = {American Physical Society},
  doi = {10.1103/lkwg-4dbt},
  url = {https://link.aps.org/doi/10.1103/lkwg-4dbt}
}

@article{Magni2025anticonc,
  title = {{Anticoncentration in Clifford Circuits and Beyond: From Random Tensor Networks to Pseudomagic States}},
  author = {Magni, Beatrice and Christopoulos, Alexios and De Luca, Andrea and Turkeshi, Xhek},
  journal = {Phys. Rev. X},
  volume = {15},
  issue = {3},
  pages = {031071},
  numpages = {16},
  year = {2025},
  month = {Sep},
  publisher = {American Physical Society},
  doi = {10.1103/p8dn-glcw},
  url = {https://link.aps.org/doi/10.1103/p8dn-glcw}
}

@article{CalabreseCardy2009,
  author  = {Calabrese, Pasquale and Cardy, John},
  title   = {Entanglement entropy and conformal field theory},
  journal = {J. Phys. A: Math. Theor.},
  volume  = {42},
  pages   = {504005},
  year    = {2009},
  doi     = {10.1088/1751-8113/42/50/504005}
}

@article{Nahum2018,
  author  = {Nahum, Adam and Vijay, Sagar and Haah, Jeongwan},
  title   = {Operator Spreading in Random Unitary Circuits},
  journal = {Phys. Rev. X},
  volume  = {8},
  pages   = {021014},
  year    = {2018},
  doi     = {10.1103/PhysRevX.8.021014}
}

@article{vonKeyserlingk2018,
  author  = {von Keyserlingk, C. W. and Rakovszky, Tibor and Pollmann, Frank and Sondhi, S. L.},
  title   = {Operator Hydrodynamics, {OTOCs}, and Entanglement Growth in Systems without Conservation Laws},
  journal = {Phys. Rev. X},
  volume  = {8},
  pages   = {021013},
  year    = {2018},
  doi     = {10.1103/PhysRevX.8.021013}
}

@article{Khemani2018,
  author  = {Khemani, Vedika and Vishwanath, Ashvin and Huse, David A.},
  title   = {Operator Spreading and the Emergence of Dissipative Hydrodynamics under Unitary Evolution with Conservation Laws},
  journal = {Phys. Rev. X},
  volume  = {8},
  pages   = {031057},
  year    = {2018},
  doi     = {10.1103/PhysRevX.8.031057}
}

@article{Chan2018,
  author  = {Chan, Amos and De Luca, Andrea and Chalker, J. T.},
  title   = {Spectral Statistics in Spatially Extended Chaotic Quantum Many-Body Systems},
  journal = {Phys. Rev. Lett.},
  volume  = {121},
  pages   = {060601},
  year    = {2018},
  doi     = {10.1103/PhysRevLett.121.060601}
}

@article{ZhouNahum2019,
  author  = {Zhou, Tianci and Nahum, Adam},
  title   = {Emergent statistical mechanics of entanglement in random unitary circuits},
  journal = {Phys. Rev. B},
  volume  = {99},
  pages   = {174205},
  year    = {2019},
  doi     = {10.1103/PhysRevB.99.174205}
}

@article{ZhouNahum2020,
  author  = {Zhou, Tianci and Nahum, Adam},
  title   = {Entanglement Membrane in Chaotic Many-Body Systems},
  journal = {Phys. Rev. X},
  volume  = {10},
  pages   = {031066},
  year    = {2020},
  doi     = {10.1103/PhysRevX.10.031066}
}

@article{Sierant2023PRL,
  author  = {Sierant, Piotr and Schir{\`o}, Marco and Lewenstein, Maciej and Turkeshi, Xhek},
  title   = {Entanglement Growth and Minimal Membranes in $(d+1)$ Random Unitary Circuits},
  journal = {Phys. Rev. Lett.},
  volume  = {131},
  pages   = {230403},
  year    = {2023},
  doi     = {10.1103/PhysRevLett.131.230403}
}

@article{Sommers2024,
  author  = {Sommers, Grace M. and Gopalakrishnan, Sarang and Gullans, Michael J. and Huse, David A.},
  title   = {Zero-temperature entanglement membranes in quantum circuits},
  journal = {Phys. Rev. B},
  volume  = {110},
  pages   = {064311},
  year    = {2024},
  doi     = {10.1103/PhysRevB.110.064311}
}

@article{Bertini2018,
  author  = {Bertini, Bruno and Kos, Pavel and Prosen, Toma{\v{z}}},
  title   = {Exact Spectral Form Factor in a Minimal Model of Many-Body Quantum Chaos},
  journal = {Phys. Rev. Lett.},
  volume  = {121},
  pages   = {264101},
  year    = {2018},
  doi     = {10.1103/PhysRevLett.121.264101}
}

@article{Kos2018,
  author  = {Kos, Pavel and Ljubotina, Marko and Prosen, Toma{\v{z}}},
  title   = {Many-Body Quantum Chaos: Analytic Connection to Random Matrix Theory},
  journal = {Phys. Rev. X},
  volume  = {8},
  pages   = {021062},
  year    = {2018},
  doi     = {10.1103/PhysRevX.8.021062}
}

@article{Piroli2020,
  author  = {Piroli, Lorenzo and Bertini, Bruno and Cirac, J. Ignacio and Prosen, Toma{\v{z}}},
  title   = {Exact dynamics in dual-unitary quantum circuits},
  journal = {Phys. Rev. B},
  volume  = {101},
  pages   = {094304},
  year    = {2020},
  doi     = {10.1103/PhysRevB.101.094304}
}

@article{NahumSkinner2020,
  author  = {Nahum, Adam and Skinner, Brian},
  title   = {Entanglement and dynamics of diffusion-annihilation processes with {Majorana} defects},
  journal = {Phys. Rev. Res.},
  volume  = {2},
  pages   = {023288},
  year    = {2020},
  doi     = {10.1103/PhysRevResearch.2.023288}
}

@article{Swann2023,
  title = {Spacetime picture for entanglement generation in noisy fermion chains},
  author = {Swann, Tobias and Bernard, Denis and Nahum, Adam},
  journal = {Phys. Rev. B},
  volume = {112},
  issue = {6},
  pages = {064301},
  numpages = {23},
  year = {2025},
  month = {Aug},
  publisher = {American Physical Society},
  doi = {10.1103/PhysRevB.112.064301},
  url = {https://link.aps.org/doi/10.1103/PhysRevB.112.064301}
}

@article{Bauer2017,
  author  = {Bauer, Michel and Bernard, Denis and Jin, Tony},
  title   = {Stochastic dissipative quantum spin chains ({I}): Quantum fluctuating discrete hydrodynamics},
  journal = {SciPost Phys.},
  volume  = {3},
  pages   = {033},
  year    = {2017},
  doi     = {10.21468/SciPostPhys.3.5.033}
}

@article{BernardPiroli2021,
  author  = {Bernard, Denis and Piroli, Lorenzo},
  title   = {Entanglement distribution in the quantum symmetric simple exclusion process},
  journal = {Phys. Rev. E},
  volume  = {104},
  pages   = {014146},
  year    = {2021},
  doi     = {10.1103/PhysRevE.104.014146}
}

@article{Roosz2016,
  author  = {Ro{\'o}sz, Gerg{\H{o}} and Juh{\'a}sz, R{\'o}bert and Igl{\'o}i, Ferenc},
  title   = {Nonequilibrium dynamics of the {Ising} chain in a fluctuating transverse field},
  journal = {Phys. Rev. B},
  volume  = {93},
  pages   = {134305},
  year    = {2016},
  doi     = {10.1103/PhysRevB.93.134305}
}

@article{Leone2023,
  author  = {Leone, Lorenzo and Oliviero, Salvatore F. E. and Hamma, Alioscia},
  title   = {Nonstabilizerness determining the hardness of direct fidelity estimation},
  journal = {Phys. Rev. A},
  volume  = {107},
  pages   = {022429},
  year    = {2023},
  doi     = {10.1103/PhysRevA.107.022429}
}

@article{LeoneBittel2024,
  author  = {Leone, Lorenzo and Bittel, Lennart},
  title   = {Stabilizer entropies are monotones for magic-state resource theory},
  journal = {Phys. Rev. A},
  volume  = {110},
  pages   = {L040403},
  year    = {2024},
  doi     = {10.1103/PhysRevA.110.L040403}
}

@article{HaugPiroli2023PRB,
  author  = {Haug, Tobias and Piroli, Lorenzo},
  title   = {Quantifying nonstabilizerness of matrix product states},
  journal = {Phys. Rev. B},
  volume  = {107},
  pages   = {035148},
  year    = {2023},
  doi     = {10.1103/PhysRevB.107.035148}
}

@article{HaugPiroli2023Q,
  author  = {Haug, Tobias and Piroli, Lorenzo},
  title   = {Stabilizer entropies and nonstabilizerness monotones},
  journal = {Quantum},
  volume  = {7},
  pages   = {1092},
  year    = {2023},
  doi     = {10.22331/q-2023-08-28-1092}
}

@article{LamiCollura2023,
  author  = {Lami, Guglielmo and Collura, Mario},
  title   = {Nonstabilizerness via Perfect {Pauli} Sampling of Matrix Product States},
  journal = {Phys. Rev. Lett.},
  volume  = {131},
  pages   = {180401},
  year    = {2023},
  doi     = {10.1103/PhysRevLett.131.180401}
}

@article{LamiCollura2024,
  author  = {Lami, Guglielmo and Collura, Mario},
  title   = {Unveiling the Stabilizer Group of a Matrix Product State},
  journal = {Phys. Rev. Lett.},
  volume  = {133},
  pages   = {010602},
  year    = {2024},
  doi     = {10.1103/PhysRevLett.133.010602}
}

@article{Tarabunga2023,
  author  = {Tarabunga, Poetri Sonya and Tirrito, Emanuele and Chanda, Titas and Dalmonte, Marcello},
  title   = {Many-Body Magic via {Pauli}-{Markov} Chains---From Criticality to Gauge Theories},
  journal = {PRX Quantum},
  volume  = {4},
  pages   = {040317},
  year    = {2023},
  doi     = {10.1103/PRXQuantum.4.040317}
}

@article{Tarabunga2024PRL,
  author  = {Tarabunga, Poetri Sonya and Tirrito, Emanuele and Ba{\~n}uls, Mari Carmen and Dalmonte, Marcello},
  title   = {Nonstabilizerness via Matrix Product States in the {Pauli} Basis},
  journal = {Phys. Rev. Lett.},
  volume  = {133},
  pages   = {010601},
  year    = {2024},
  doi     = {10.1103/PhysRevLett.133.010601}
}

@article{Frau2024,
  author  = {Frau, Martina and Tarabunga, Poetri Sonya and Collura, Mario and Dalmonte, Marcello and Tirrito, Emanuele},
  title   = {Nonstabilizerness versus entanglement in matrix product states},
  journal = {Phys. Rev. B},
  volume  = {110},
  pages   = {045101},
  year    = {2024},
  doi     = {10.1103/PhysRevB.110.045101}
}

@article{Tirrito2024flatness,
  author  = {Tirrito, Emanuele and Tarabunga, Poetri Sonya and Lami, Guglielmo and Chanda, Titas and Leone, Lorenzo and Oliviero, Salvatore F. E. and Dalmonte, Marcello and Collura, Mario and Hamma, Alioscia},
  title   = {Quantifying nonstabilizerness through entanglement spectrum flatness},
  journal = {Phys. Rev. A},
  volume  = {109},
  pages   = {L040401},
  year    = {2024},
  doi     = {10.1103/PhysRevA.109.L040401}
}

@article{TurkeshiDymarskySierant2025,
  author  = {Turkeshi, Xhek and Dymarsky, Anatoly and Sierant, Piotr},
  title   = {Pauli spectrum and nonstabilizerness of typical quantum many-body states},
  journal = {Phys. Rev. B},
  volume  = {111},
  pages   = {054301},
  year    = {2025},
  doi     = {10.1103/PhysRevB.111.054301}
}

@article{Rattacaso2023,
  author  = {Rattacaso, Davide and Leone, Lorenzo and Oliviero, Salvatore F. E. and Hamma, Alioscia},
  title   = {Stabilizer entropy dynamics after a quantum quench},
  journal = {Phys. Rev. A},
  volume  = {108},
  pages   = {042407},
  year    = {2023},
  doi     = {10.1103/PhysRevA.108.042407}
}

@article{HaugAolitaKim2024,
  doi = {10.22331/q-2025-07-21-1801},
  url = {https://doi.org/10.22331/q-2025-07-21-1801},
  title = {Probing quantum complexity via universal saturation of stabilizer entropies},
  author = {Haug, Tobias and Aolita, Leandro and Kim, M.S.},
  journal = {{Quantum}},
  issn = {2521-327X},
  publisher = {{Verein zur F{\"{o}}rderung des Open Access Publizierens in den Quantenwissenschaften}},
  volume = {9},
  pages = {1801},
  month = jul,
  year = {2025}
}

@article{MontanaLopez2024,
doi = {10.1088/1751-8121/ad85b0},
url = {https://doi.org/10.1088/1751-8121/ad85b0},
year = {2024},
month = {nov},
publisher = {IOP Publishing},
volume = {57},
number = {47},
pages = {475301},
author = {Montañà López, Jordi Arnau and Kos, Pavel},
title = {{Exact solution of long-range stabilizer Rényi entropy in the dual-unitary XXZ model}},
journal = {Journal of Physics A: Mathematical and Theoretical},
}

@article{Gu2024,
  title = {{Pseudomagic Quantum States}},
  author = {Gu, Andi and Leone, Lorenzo and Ghosh, Soumik and Eisert, Jens and Yelin, Susanne F. and Quek, Yihui},
  journal = {Phys. Rev. Lett.},
  volume = {132},
  issue = {21},
  pages = {210602},
  numpages = {7},
  year = {2024},
  month = {May},
  publisher = {American Physical Society},
  doi = {10.1103/PhysRevLett.132.210602},
  url = {https://link.aps.org/doi/10.1103/PhysRevLett.132.210602}
}

@misc{paviglianiti2026truecostfactoringlinking,
      title={{The true cost of factoring: Linking magic and number-theoretic complexity in Shor's algorithm}}, 
      author={Alessio Paviglianiti and Matteo Seclì and Emanuele Tirrito and Vincenzo Savona},
      year={2026},
      eprint={2605.05347},
      archivePrefix={arXiv},
      primaryClass={quant-ph},
      url={https://arxiv.org/abs/2605.05347}, 
}

@misc{paviglianiti2026magicgroversalgorithmrole,
      title={{Magic in Grover's Algorithm and the Role of Oracle Synthesis}}, 
      author={Alessio Paviglianiti and Vincenzo Savona},
      year={2026},
      eprint={2610.37772},
      archivePrefix={arXiv},
      primaryClass={quant-ph},
      url={https://arxiv.org/abs/2610.37772}, 
}

@article{Niroula2024,
  author  = {Niroula, Pradeep and White, Christopher David and Wang, Qingfeng and Johri, Sonika and Zhu, Daiwei and Monroe, Christopher and Noel, Crystal and Gullans, Michael J.},
  title   = {Phase transition in magic with random quantum circuits},
  journal = {Nat. Phys.},
  volume  = {20},
  pages   = {1786--1792},
  year    = {2024},
  doi     = {10.1038/s41567-024-02637-3}
}

@article{Turkeshi2024NatPhys,
  author  = {Turkeshi, Xhek},
  title   = {Coherent errors make magic},
  journal = {Nat. Phys.},
  volume  = {20},
  pages   = {1696--1697},
  year    = {2024},
  doi     = {10.1038/s41567-024-02620-y}
}

@article{Fux2024,
  author  = {Fux, Gerald E. and Tirrito, Emanuele and Dalmonte, Marcello and Fazio, Rosario},
  title   = {Entanglement--nonstabilizerness separation in hybrid quantum circuits},
  journal = {Phys. Rev. Res.},
  volume  = {6},
  pages   = {L042030},
  year    = {2024},
  doi     = {10.1103/PhysRevResearch.6.L042030}
}

@article{Szombathy2025,
  title = {{Spectral properties versus magic generation in $T$-doped random Clifford circuits}},
  author = {Szombathy, Dominik and Valli, Angelo and Moca, C{\ifmmode \u{a}\else \u{a}\fi{}}t{\ifmmode \u{a}\else \u{a}\fi{}}lin Pa{\ifmmode \mbox{\c{s}}\else \c{s}\fi{}}cu and Asb{\'o}th, J{\'a}nos and Farkas, L{\'o}r{\'a}nt and Rakovszky, Tibor and Zar{\'a}nd, Gergely},
  journal = {Phys. Rev. Res.},
  volume = {7},
  issue = {4},
  pages = {043080},
  numpages = {13},
  year = {2025},
  month = {Oct},
  publisher = {American Physical Society},
  doi = {10.1103/557f-6tpb},
  url = {https://link.aps.org/doi/10.1103/557f-6tpb}
}

@article{Hou2025,
	author = {Hou, Zong-Yue and Cao, ChunJun and Yang, Zhi-Cheng},
	date = {2026/05/11},
	doi = {10.1038/s41534-026-01265-4},
	id = {Hou2026},
	isbn = {2056-6387},
	journal = {npj Quantum Information},
	number = {1},
	pages = {113},
	title = {Stabilizer entanglement enhances magic injection},
	url = {https://doi.org/10.1038/s41534-026-01265-4},
	volume = {12},
	year = {2026}}

@article{Oliviero2021,
  author  = {Oliviero, Salvatore F. E. and Leone, Lorenzo and Hamma, Alioscia},
  title   = {Transitions in entanglement complexity in random quantum circuits by measurements},
  journal = {Phys. Lett. A},
  volume  = {418},
  pages   = {127721},
  year    = {2021},
  doi     = {10.1016/j.physleta.2021.127721}
}

@article{Fux2024disentangle,
  title = {Disentangling Magic States with Classically Simulable Quantum Circuits},
  author = {Fux, Gerald E. and B{\'e}ri, Benjamin and Fazio, Rosario and Tirrito, Emanuele},
  journal = {Phys. Rev. Lett.},
  volume = {135},
  issue = {26},
  pages = {260605},
  numpages = {8},
  year = {2025},
  month = {Dec},
  publisher = {American Physical Society},
  doi = {10.1103/ggp1-byj1},
  url = {https://link.aps.org/doi/10.1103/ggp1-byj1}
}

@misc{fioroni2026,
      title={Noise-induced classical phases in optimally-unraveled random quantum circuits},
      author={Lorenzo Fioroni and Filippo Ferrari and Emanuele Tirrito},
      year={2026},
      eprint={2609.16160},
      archivePrefix={arXiv},
      primaryClass={quant-ph},
      url={https://arxiv.org/abs/2609.16160},
}

@article{MasotLlima2024,
  author  = {Masot-Llima, Sergi and Garcia-Saez, Artur},
  title   = {Stabilizer Tensor Networks: Universal Quantum Simulator on a Basis of Stabilizer States},
  journal = {Phys. Rev. Lett.},
  volume  = {133},
  pages   = {230601},
  year    = {2024},
  doi     = {10.1103/PhysRevLett.133.230601}
}

@article{Qian2024,
  author  = {Qian, Xiangjian and Huang, Jiale and Qin, Mingpu},
  title   = {Augmenting Density Matrix Renormalization Group with {Clifford} Circuits},
  journal = {Phys. Rev. Lett.},
  volume  = {133},
  pages   = {190402},
  year    = {2024},
  doi     = {10.1103/PhysRevLett.133.190402}
}

@article{LiuClark2024,
  title = {{Classical simulability of $\mathrm{Clifford}+T$ circuits with Clifford-augmented matrix product states}},
  author = {Liu, Zejun and Clark, Bryan K.},
  journal = {Phys. Rev. Res.},
  volume = {8},
  issue = {2},
  pages = {023116},
  numpages = {27},
  year = {2026},
  month = {May},
  publisher = {American Physical Society},
  doi = {10.1103/ybnf-rjw8},
  url = {https://link.aps.org/doi/10.1103/ybnf-rjw8}
}

@article{LamiHaugDeNardis2025,
  author  = {Lami, Guglielmo and Haug, Tobias and De Nardis, Jacopo},
  title   = {Quantum State Designs with {Clifford}-Enhanced Matrix Product States},
  journal = {PRX Quantum},
  volume  = {6},
  pages   = {010345},
  year    = {2025},
  doi     = {10.1103/PRXQuantum.6.010345}
}

@article{Webb2016,
  author  = {Webb, Zak},
  title   = {The {Clifford} group forms a unitary 3-design},
  journal = {Quantum Inf. Comput.},
  volume  = {16},
  pages   = {1379--1400},
  year    = {2016}
}

@article{Zhu2017,
  author  = {Zhu, Huangjun},
  title   = {Multiqubit {Clifford} groups are unitary 3-designs},
  journal = {Phys. Rev. A},
  volume  = {96},
  pages   = {062336},
  year    = {2017},
  doi     = {10.1103/PhysRevA.96.062336}
}

@article{Gross2021,
  author  = {Gross, David and Nezami, Sepehr and Walter, Michael},
  title   = {Schur--{Weyl} duality for the {Clifford} group with applications: Property testing, a robust {Hudson} theorem, and de {Finetti} representations},
  journal = {Commun. Math. Phys.},
  volume  = {385},
  pages   = {1325--1393},
  year    = {2021},
  doi     = {10.1007/s00220-021-04118-7}
}

@article{Brandao2016,
  author  = {Brand{\~a}o, Fernando G. S. L. and Harrow, Aram W. and Horodecki, Micha{\l}},
  title   = {Local Random Quantum Circuits are Approximate Polynomial-Designs},
  journal = {Commun. Math. Phys.},
  volume  = {346},
  pages   = {397--434},
  year    = {2016},
  doi     = {10.1007/s00220-016-2706-8}
}

@article{RobertsYoshida2017,
  author  = {Roberts, Daniel A. and Yoshida, Beni},
  title   = {Chaos and complexity by design},
  journal = {J. High Energy Phys.},
  volume  = {2017},
  number  = {4},
  pages   = {121},
  year    = {2017},
  doi     = {10.1007/JHEP04(2017)121}
}

@article{Haferkamp2022,
  author  = {Haferkamp, Jonas},
  title   = {Random quantum circuits are approximate unitary $t$-designs in depth ${O}(nt^{5+o(1)})$},
  journal = {Quantum},
  volume  = {6},
  pages   = {795},
  year    = {2022},
  doi     = {10.22331/q-2022-09-08-795}
}

@article{Schuster2025,
  author  = {Schuster, Thomas and Haferkamp, Jonas and Huang, Hsin-Yuan},
  title   = {Random unitaries in extremely low depth},
  journal = {Science},
  volume  = {389},
  pages   = {92--96},
  year    = {2025},
  doi     = {10.1126/science.adv8590}
}

@article{LaRacuente2024,
   title={{Approximate Unitary k-Designs from Shallow, Low-Communication Circuits}},
   volume={407},
   ISSN={1432-0916},
   url={http://dx.doi.org/10.1007/s00220-025-05542-9},
   DOI={10.1007/s00220-025-05542-9},
   number={3},
   journal={Communications in Mathematical Physics},
   publisher={Springer Science and Business Media LLC},
   author={LaRacuente, Nicholas and Leditzky, Felix},
   year={2026},
   pages={51},
   month=Feb }

@misc{Fattal2004,
  author        = {Fattal, David and Cubitt, Toby S. and Yamamoto, Yoshihisa and Bravyi, Sergey and Chuang, Isaac L.},
  title         = {Entanglement in the stabilizer formalism},
  year          = {2004},
  eprint        = {quant-ph/0406168},
  archivePrefix = {arXiv}
}

@article{Hamma2005,
  author  = {Hamma, Alioscia and Ionicioiu, Radu and Zanardi, Paolo},
  title   = {Bipartite entanglement and entropic boundary law in lattice spin systems},
  journal = {Phys. Rev. A},
  volume  = {71},
  pages   = {022315},
  year    = {2005},
  doi     = {10.1103/PhysRevA.71.022315}
}

@article{AudenaertPlenio2005,
  author  = {Audenaert, Koenraad M. R. and Plenio, Martin B.},
  title   = {Entanglement on mixed stabilizer states: normal forms and reduction procedures},
  journal = {New J. Phys.},
  volume  = {7},
  pages   = {170},
  year    = {2005},
  doi     = {10.1088/1367-2630/7/1/170}
}

@article{SmithLeung2006,
  author  = {Smith, Graeme and Leung, Debbie},
  title   = {Typical entanglement of stabilizer states},
  journal = {Phys. Rev. A},
  volume  = {74},
  pages   = {062314},
  year    = {2006},
  doi     = {10.1103/PhysRevA.74.062314}
}

@article{DahlstenOliveiraPlenio2007,
  author  = {Dahlsten, Oscar C. O. and Oliveira, Roberto and Plenio, Martin B.},
  title   = {The emergence of typical entanglement in two-party random processes},
  journal = {J. Phys. A: Math. Theor.},
  volume  = {40},
  pages   = {8081--8108},
  year    = {2007},
  doi     = {10.1088/1751-8113/40/28/S16}
}

@article{Li2019,
  author  = {Li, Yaodong and Chen, Xiao and Fisher, Matthew P. A.},
  title   = {Measurement-driven entanglement transition in hybrid quantum circuits},
  journal = {Phys. Rev. B},
  volume  = {100},
  pages   = {134306},
  year    = {2019},
  doi     = {10.1103/PhysRevB.100.134306}
}

@article{Choi2020,
  author  = {Choi, Soonwon and Bao, Yimu and Qi, Xiao-Liang and Altman, Ehud},
  title   = {Quantum Error Correction in Scrambling Dynamics and Measurement-Induced Phase Transition},
  journal = {Phys. Rev. Lett.},
  volume  = {125},
  pages   = {030505},
  year    = {2020},
  doi     = {10.1103/PhysRevLett.125.030505}
}

@article{GullansHuse2020PRX,
  author  = {Gullans, Michael J. and Huse, David A.},
  title   = {Dynamical Purification Phase Transition Induced by Quantum Measurements},
  journal = {Phys. Rev. X},
  volume  = {10},
  pages   = {041020},
  year    = {2020},
  doi     = {10.1103/PhysRevX.10.041020}
}

@article{Jian2020,
  author  = {Jian, Chao-Ming and You, Yi-Zhuang and Vasseur, Romain and Ludwig, Andreas W. W.},
  title   = {Measurement-induced criticality in random quantum circuits},
  journal = {Phys. Rev. B},
  volume  = {101},
  pages   = {104302},
  year    = {2020},
  doi     = {10.1103/PhysRevB.101.104302}
}

@misc{Haug2026FAF,
  author        = {Haug, Tobias and Turkeshi, Xhek and Sierant, Piotr},
  title         = {{Practical Tests and Witnesses of Fermionic non-Gaussianity}},
  year          = {2026},
  eprint        = {2605.26218},
  archivePrefix = {arXiv},
  primaryClass  = {quant-ph}
}

@misc{Turkeshi2026Williamson,
  author        = {Turkeshi, Xhek and Sierant, Piotr and Tarabunga, Poetri Sonya},
  title         = {{Williamson majorization theory of fermionic non-Gaussianity}},
  year          = {2026},
  eprint        = {2608.10140},
  archivePrefix = {arXiv},
  primaryClass  = {quant-ph}
}

@misc{Falcao2026,
  author        = {Nic{\'a}cio Falc{\~a}o, Pedro R. and Zakrzewski, Jakub and Sierant, Piotr},
  title         = {Fermionic magic resources in disordered quantum spin chains},
  year          = {2026},
  eprint        = {2602.00245},
  archivePrefix = {arXiv},
  primaryClass  = {quant-ph}
}

@article{Tarabunga2026Bell,
  title = {{Fermionic Non-Gaussianity via Bell Sampling: Monotones and Efficient Quantum Algorithms}},
  author = {Tarabunga, Poetri Sonya},
  journal = {PRX Quantum},
  volume = {7},
  issue = {3},
  pages = {033065},
  numpages = {45},
  year = {2026},
  month = {Sep},
  publisher = {American Physical Society},
  doi = {10.1103/1bkz-7wf2},
  url = {https://link.aps.org/doi/10.1103/1bkz-7wf2}
}

@misc{Lakkaraju2026,
  author        = {Lakkaraju, Leela Ganesh Chandra and Varikuti, Naga Dileep and Hauke, Philipp},
  title         = {{Fermionic non-Gaussianity via computable measures and experimentally accessible bounds}},
  year          = {2026},
  eprint        = {2610.17219},
  archivePrefix = {arXiv},
  primaryClass  = {quant-ph}
}

@article{Amico2008,
  author  = {Amico, Luigi and Fazio, Rosario and Osterloh, Andreas and Vedral, Vlatko},
  title   = {Entanglement in many-body systems},
  journal = {Rev. Mod. Phys.},
  volume  = {80},
  pages   = {517},
  year    = {2008},
  doi     = {10.1103/RevModPhys.80.517}
}

@article{Laflorencie2016,
  author  = {Laflorencie, Nicolas},
  title   = {Quantum entanglement in condensed matter systems},
  journal = {Phys. Rep.},
  volume  = {646},
  pages   = {1--59},
  year    = {2016},
  doi     = {10.1016/j.physrep.2016.06.008}
}

@article{Aditya2026resources,
  title = {Growth and spreading of quantum resources under random circuit dynamics},
  author = {Aditya, Sreemayee and Turkeshi, Xhek and Sierant, Piotr},
  journal = {Phys. Rev. Res.},
  volume = {8},
  issue = {3},
  pages = {033062},
  numpages = {13},
  year = {2026},
  month = {Jul},
  publisher = {American Physical Society},
  doi = {10.1103/79vj-nx6r},
  url = {https://link.aps.org/doi/10.1103/79vj-nx6r}
}

@article{Aditya2026coherence,
  title = {Coherence dynamics in quantum many-body systems with conservation laws},
  author = {Aditya, Sreemayee and Tirrito, Emanuele and Sierant, Piotr and Turkeshi, Xhek},
  journal = {Phys. Rev. B},
  volume = {114},
  issue = {27},
  pages = {274309},
  numpages = {27},
  year = {2026},
  month = {Nov},
  publisher = {American Physical Society},
  doi = {10.1103/cj7j-q5rx},
  url = {https://link.aps.org/doi/10.1103/cj7j-q5rx}
}

@article{Magni2026real,
  author        = {Magni, Beatrice and Heinrich, Markus and Leone, Lorenzo and Turkeshi, Xhek},
  title         = {Anticoncentration and state design of doped real {C}lifford circuits and tensor networks},
  journal       = {Phys. Rev. A},
  volume        = {113},
  pages         = {062446},
  year          = {2026},
  doi           = {10.1103/w6l4-mh6k},
  eprint        = {2512.15880},
  archivePrefix = {arXiv}
}

@misc{Iannotti2026FNL,
  author        = {Iannotti, Daniele and Magni, Beatrice and Cioli, Riccardo and Hamma, Alioscia and Turkeshi, Xhek},
  title         = {{Non-Local Magic Resources for Fermionic Gaussian States}},
  year          = {2026},
  eprint        = {2604.27049},
  archivePrefix = {arXiv}
}

@article{Tirrito2025ergodic,
  author        = {Tirrito, Emanuele and Turkeshi, Xhek and Sierant, Piotr},
  title         = {Anticoncentration and nonstabilizerness spreading under ergodic quantum dynamics},
  journal       = {Phys. Rev. Lett.},
  volume        = {135},
  pages         = {220401},
  year          = {2025},
  doi           = {10.1103/1jzy-sk9r},
  eprint        = {2412.10229},
  archivePrefix = {arXiv}
}

@misc{Zhang2026barrier,
  author        = {Zhang, Lv and Zhang, Shi-Xin and Fan, Heng and Liu, Shuo},
  title         = {Revealing Entanglement-Growth Mechanisms through the Magic Barrier},
  year          = {2026},
  eprint        = {2607.09875},
  archivePrefix = {arXiv}
}

@article{Xiao2026mpemba,
  title = {{Nonstabilizerness Mpemba effects}},
  author = {Xiao, Zhenyu and Zhang, Hao-Kai and Liu, Shuo},
  journal = {Phys. Rev. B},
  pages = {},
  year = {2026},
  month = {Nov},
  publisher = {American Physical Society},
  doi = {10.1103/h7vb-gc5d},
  url = {https://link.aps.org/doi/10.1103/h7vb-gc5d}
}

@article{Liu2024noisy,
  title = {{Entanglement Structure and Information Protection in Noisy Hybrid Quantum Circuits}},
  author = {Liu, Shuo and Li, Ming-Rui and Zhang, Shi-Xin and Jian, Shao-Kai},
  journal = {Phys. Rev. Lett.},
  volume = {132},
  issue = {24},
  pages = {240402},
  numpages = {8},
  year = {2024},
  month = {Jun},
  publisher = {American Physical Society},
  doi = {10.1103/PhysRevLett.132.240402},
  url = {https://link.aps.org/doi/10.1103/PhysRevLett.132.240402}
}

@misc{LeoneBittel2026fermion,
  author        = {Leone, Lorenzo and Bittel, Lennart},
  title         = {{Fermionic entropy: an efficiently measurable strong monotone for non-Gaussianity}},
  year          = {2026},
  eprint        = {2607.29670},
  archivePrefix = {arXiv}
}

@article{Leone2026cost,
  author        = {Leone, Lorenzo and Oliviero, Salvatore F. E. and Hamma, Alioscia and Eisert, Jens and Bittel, Lennart},
  title         = {Non-{C}lifford cost of random unitaries},
  journal       = {PRX Quantum},
  volume        = {7},
  pages         = {020321},
  year          = {2026},
  doi           = {10.1103/25v1-my1x},
  eprint        = {2505.10110},
  archivePrefix = {arXiv}
}

@article{BittelLeone2026operational,
  doi = {10.22331/q-2026-04-15-2069},
  url = {https://doi.org/10.22331/q-2026-04-15-2069},
  title = {Operational interpretation of the {S}tabilizer {E}ntropy},
  author = {Bittel, Lennart and Leone, Lorenzo},
  journal = {{Quantum}},
  issn = {2521-327X},
  publisher = {{Verein zur F{\"{o}}rderung des Open Access Publizierens in den Quantenwissenschaften}},
  volume = {10},
  pages = {2069},
  month = apr,
  year = {2026}
}

@article{Iannotti2025random,
  author        = {Iannotti, Daniele and Esposito, Gianluca and Campos Venuti, Lorenzo and Hamma, Alioscia},
  title         = {Entanglement and Stabilizer entropies of random bipartite pure quantum states},
  journal       = {Quantum},
  volume        = {9},
  pages         = {1797},
  year          = {2025},
  doi           = {10.22331/q-2025-07-21-1797},
  eprint        = {2501.19261},
  archivePrefix = {arXiv}
}

@misc{Viscardi2026nonlocal,
  author        = {Viscardi, Michele and Leone, Lorenzo and Hamma, Alioscia},
  title         = {Non-local Magic: closed-form solution and equivalence with magic of purification},
  year          = {2026},
  eprint        = {2609.04119},
  archivePrefix = {arXiv}
}

@misc{Tirrito2025monitored,
  author        = {Tirrito, Emanuele and Lumia, Luca and Paviglianiti, Alessio and Lami, Guglielmo and Silva, Alessandro and Turkeshi, Xhek and Collura, Mario},
  title         = {Magic phase transitions in monitored gaussian fermions},
  year          = {2025},
  eprint        = {2507.07179},
  archivePrefix = {arXiv}
}

@misc{Sierant2026encoding,
  author        = {Sierant, Piotr and Turkeshi, Xhek},
  title         = {Theory of Magic Phase Transitions in Encoding-Decoding Circuits},
  year          = {2026},
  eprint        = {2603.00235},
  archivePrefix = {arXiv}
}

@misc{Magni2026purification,
  author        = {Magni, Beatrice and Gerbino, Federico and Turkeshi, Xhek and De Luca, Andrea},
  title         = {Universal purification dynamics of monitored {C}lifford circuits},
  year          = {2026},
  eprint        = {2607.06683},
  archivePrefix = {arXiv}
}

@article{Backer2019,
  author  = {B{\"a}cker, Arnd and Haque, Masudul and Khaymovich, Ivan M.},
  title   = {Multifractal dimensions for random matrices, chaotic quantum maps, and many-body systems},
  journal = {Phys. Rev. E},
  volume  = {100},
  pages   = {032117},
  year    = {2019},
  doi     = {10.1103/PhysRevE.100.032117}
}

@article{DeTomasi2020,
  author  = {De Tomasi, Giuseppe and Khaymovich, Ivan M.},
  title   = {Multifractality Meets Entanglement: Relation for Nonergodic Extended States},
  journal = {Phys. Rev. Lett.},
  volume  = {124},
  pages   = {200602},
  year    = {2020},
  doi     = {10.1103/PhysRevLett.124.200602}
}

@article{Bao2020,
  author  = {Bao, Yimu and Choi, Soonwon and Altman, Ehud},
  title   = {Theory of the phase transition in random unitary circuits with measurements},
  journal = {Phys. Rev. B},
  volume  = {101},
  pages   = {104301},
  year    = {2020},
  doi     = {10.1103/PhysRevB.101.104301}
}

@article{Buchhold2021,
  author  = {Buchhold, M. and Minoguchi, Y. and Altland, A. and Diehl, S.},
  title   = {Effective Theory for the Measurement-Induced Phase Transition of {Dirac} Fermions},
  journal = {Phys. Rev. X},
  volume  = {11},
  pages   = {041004},
  year    = {2021},
  doi     = {10.1103/PhysRevX.11.041004}
}

@article{Coppola2022,
  author  = {Coppola, Michele and Tirrito, Emanuele and Karevski, Dragi and Collura, Mario},
  title   = {Growth of entanglement entropy under local projective measurements},
  journal = {Phys. Rev. B},
  volume  = {105},
  pages   = {094303},
  year    = {2022},
  doi     = {10.1103/PhysRevB.105.094303}
}

@article{Fava2023,
  author  = {Fava, Michele and Piroli, Lorenzo and Swann, Tobias and Bernard, Denis and Nahum, Adam},
  title   = {Nonlinear Sigma Models for Monitored Dynamics of Free Fermions},
  journal = {Phys. Rev. X},
  volume  = {13},
  pages   = {041045},
  year    = {2023},
  doi     = {10.1103/PhysRevX.13.041045}
}

@article{Poboiko2025,
  author  = {Poboiko, Igor and P{\"o}pperl, Paul and Gornyi, Igor V. and Mirlin, Alexander D.},
  title   = {Measurement-induced transitions for interacting fermions},
  journal = {Phys. Rev. B},
  volume  = {111},
  pages   = {024204},
  year    = {2025},
  doi     = {10.1103/PhysRevB.111.024204}
}

@article{Collura2026nonlocal,
  author        = {Collura, Mario and B{\'e}ri, Benjamin and Tirrito, Emanuele},
  title         = {Nonlocal nonstabilizerness in free fermion models},
  journal       = {arXiv preprint arXiv:2604.27055},
  year          = {2026},
  eprint        = {2604.27055},
  archivePrefix = {arXiv},
  primaryClass  = {quant-ph}
}

\end{document}